\documentclass[aps,preprint,pre]{revtex4-2}
\usepackage{graphicx}
\usepackage{lipsum}
\usepackage{amsmath}
\usepackage{amssymb}
\usepackage{mathtools}
\usepackage{color}
\usepackage[T1]{fontenc}

\begin{document}

\title{
The distribution of shortest path lengths 
\\
in a class of subcritical configuration-model networks 
}

\author{Barak Budnick, Ofer Biham and Eytan Katzav}
\affiliation{
Racah Institute of Physics, 
The Hebrew University, 
Jerusalem 9190401, Israel}

\begin{abstract}

We present analytical results for the distribution of shortest path lengths (DSPL) 
in subcritical configuration-model networks.
Such networks consist of finite tree components whose sizes $s$
are non-extensive in the overall network size $N$.
We show that 
the DSPL 
between pairs of nodes that reside on the same tree component 
follows a geometric distribution of the form
$P(L=\ell | L < \infty) = (1 - \langle K_{\rm ex} \rangle) \langle K_{\rm ex} \rangle^{\ell-1}$,
where $\langle K_{\rm ex} \rangle < 1$ 
is the mean excess-degree of the network.
This implies that the DSPL does not depend on other features of the degree 
distribution $P(K=k)$.
Focusing on degree distributions that
belong to the natural exponential family of discrete distributions,
we use the Lagrange inversion method to 
obtain a closed-form expression for
the DSPL on trees of size $s$,
denoted by
$P(L=\ell | S=s)$.
The inversion is enabled by the fact that for such degree distributions
the distribution
$P(L=\ell | S=s)$ 
does not depend on the mean degree $c$ of the network
from which the tree components of size $s$ were extracted. 
We apply this approach to configuration-model
networks with negative-binomial, exponential, Poisson and binomial 
degree distributions 
and calculate
the mean distance 
${\mathbb E}[L|S=s]$
between pairs of nodes that reside on a 
tree component of size $s$.
For the nondegenerate branching families, 
the mean distance $\mathbb{E}[L\mid S=s]$ scales as $\sqrt{s}$, 
implying that their tree components are not small-world networks. 
In the large-$s$ limit, the distribution of $L/\sqrt{s}$ converges to 
a Rayleigh distribution whose scale is determined by the variance 
of the excess-degree distribution at the critical representative of the corresponding family. 
Rescaling the distance by its mean yields a universal, parameter-independent 
Rayleigh distribution. These results are consistent with the distance distribution 
between random points in the Brownian continuum random tree.

\end{abstract}


\maketitle

\newpage

\section{Introduction}

An important distinction in the theory of random networks is
between subcritical and supercritical networks
\cite{Bollobas2001}. 
Subcritical networks consist of finite tree
components whose sizes $s$ do not scale with the overall network size $N$.
In contrast, supercritical networks exhibit a giant component
that encompasses a macroscopic fraction of all the nodes in the network,
which may coexist with the finite tree components.
To study the structure of random networks and the percolation transition
between the subcritical and the supercritical regimes
it is convenient to use the
framework of configuration-model networks,
which are maximum-entropy networks subject to a prescribed degree distribution $P(K=k)$
\cite{Bollobas1980,Molloy1995,Molloy1998,Newman2001}.
A configuration-model network can be characterized by the Molloy-Reed parameter
$Q = \langle K^2 \rangle - 2 \langle K \rangle$,
where $\langle K \rangle$ and $\langle K^2 \rangle$ are the first and second moments
of $P(K=k)$, respectively.
Networks for which $Q < 0$ are subcritical, while networks for which $Q > 0$ are supercritical
\cite{Molloy1995,Molloy1998}.

The giant component of a supercritical network may 
provide a useful description of systems 
in which the connectivity is essential, such as the
World Wide Web, social networks, and infrastructure networks.
The giant component is a small-world network, namely the mean
distance between pairs of nodes on the giant component scales
logarithmically with its size
\cite{Tishby2018b}.
It includes a large number of cycles with a broad spectrum of cycle lengths
\cite{Marinari2004,Marinari2006,Bonneau2017}.
These cycles provide redundancy in the connectivity 
between pairs of nodes via multiple paths.
The redundancy helps to maintain the integrity of the giant component
upon deletion of nodes or edges due to failures or attacks.
The combination of the small-world property and the redundancy gives rise
to highly efficient channels of transport and communication 
and to the robustness of the giant component.

Subcritical networks may describe
the fragmented structure of
secure compartmentalized networks,
such as the communication networks 
of commercial enterprises, government agencies
and illicit organizations
\cite{Duijn2014}.
The structure of such networks may be determined by 
the trade-off between efficiency and security.
When security considerations outweigh efficiency 
the number of communication
lines may need to be reduced to a minimum, which 
is achieved in the case of tree structures.
Other examples of fragmented networks include 
networks that suffered multiple failures, 
large-scale attacks or epidemics,
in which the remaining functional or uninfected 
nodes form small, isolated components
\cite{Shao2008,Shao2009}.
In a tree topology each pair of nodes is connected by a single path. 
Therefore, in subcritical networks the shortest path between any pair
of nodes that reside on the same tree component is, 
in fact, the only path between them.
As a result, in subcritical networks each node of degree $k \ge 2$ is an 
articulation point, namely its deletion would break the tree component
on which it resides into at least two disconnected parts
\cite{Tian2017,Tishby2018}.
Moreover, each edge is a bredge (bridge edge), 
namely its deletion would break the tree component
on which it resides into two disconnected parts
\cite{Bonneau2020}.
In spite of their importance, the structural and 
statistical properties of subcritical networks  
have not attracted nearly as much attention as 
those of supercritical networks.

While the local structure of a random network
is characterized by the degree distribution $P(K=k)$,
the large-scale structure is captured 
by the distribution of shortest path lengths (DSPL) 
between pairs of distinct nodes.
Properties of the DSPL, 
whose probability mass function is denoted by $P(L = \ell)$, 
have been studied for supercritical configuration-model networks with different degree distributions
\cite{Dorogovtsev2003,Fronczak2004,Hofstad2005,Blondel2007,Esker2008,Katzav2015,Nitzan2016}.
It was shown that in supercritical networks 
whose degree distribution has a finite variance,
the mean distance between pairs of distinct nodes
on the giant component scales like
$\langle L \rangle \sim \ln N$
\cite{Newman2001,Dorogovtsev2003,Esker2008}.
This implies that the giant components of configuration-model networks are small-world networks
\cite{Chung2002,Fronczak2004}.
The DSPL of  
configuration-model networks 
can be calculated using 
recursion equations
\cite{Katzav2015,Nitzan2016,Tishby2018b}.
In the special case of random regular graphs (RRGs) there is a closed-form analytical expression
for the DSPL
\cite{Hofstad2005,Tishby2022},
which follows a discrete Gompertz distribution
\cite{Gompertz1825}.

The DSPL of subcritical configuration-model networks was studied
for the special case of  
Erd{\H o}s-R\'enyi (ER)
networks 
\cite{Erdos1959,Erdos1960,Erdos1961},
which exhibit a Poisson degree distribution
with mean degree  
$c = \langle K \rangle$.
These networks are subcritical for $0 < c < 1$.
In this regime the DSPL 
between pairs of random nodes that reside 
on the same tree component
is given by
\cite{Katzav2018}

\begin{equation}
P(L=\ell | L < \infty) = (1 - c) c^{\ell - 1}.
\label{eq:PLell}
\end{equation}

\noindent
Since the sizes of the tree components do not scale with $N$,
most pairs of nodes reside on different components and are
thus infinitely far away from each other.
In fact, the probability that a pair of random nodes reside on the same tree component is
$P(L < \infty) = \frac{c}{(1-c)N}$.
The DSPL between pairs of nodes that reside on the same
tree component of size $s$,
denoted by $P(L=\ell|S=s)$,
was also calculated
\cite{Budnick2023}. 
This was done by expressing the overall distribution 
$P(L=\ell)$ as a linear combination of the corresponding
conditional distributions 
$P(L=\ell|S=s)$, using
the known distribution $P(S=s)$ of tree sizes
\cite{Newman2007}.
Using an inverse transformation, the conditional distribution
$P(L=\ell|S=s)$ was extracted
\cite{Budnick2023}.
Surprisingly, this distribution
does not depend on the mean degree $c$ of the network
from which the tree components were extracted.
This is due to the fact that the ensemble of tree 
components of a given size
$s$ in subcritical ER networks is sampled uniformly 
from the set of labeled trees of size $s$
and thus does not depend on $c$.
This insight was corroborated by a direct combinatorial argument.
The moments of the DSPL were also calculated.
It was found that the mean distance between random pairs of nodes on
tree components of size $s$ satisfies
${\mathbb E}[L|S=s] \sim \sqrt{s}$,
unlike small-world networks in which the mean distance
scales logarithmically with $s$.

In this paper we derive analytical results for the DSPL  
in the broader class of 
subcritical configuration-model networks.
Such networks consist of finite tree components whose sizes $s$
are non-extensive in the network size $N$.
We show that the DSPL 
between pairs of nodes that reside on the same tree component 
follows a geometric distribution.
Focusing on a class of subcritical configuration-model 
networks in which the degree distribution
belongs to the natural exponential family of discrete distributions,
we utilize the Lagrange inversion method to 
obtain a closed-form expression for
the distribution
$P(L=\ell | S=s)$.
The inversion is enabled by the fact that in this class of
networks the conditional distribution
$P(L=\ell | S=s)$ 
does not depend on the mean degree $c$ of the network
from which the tree components of size $s$ were extracted. 
We apply this approach to configuration-model
networks with negative-binomial, exponential, Poisson and binomial 
degree distributions.
Using the distribution
$P(L=\ell | S=s)$ 
we calculate
the mean distance between pairs of nodes that reside on a 
tree component of size $s$.
It is found that
${\mathbb E}[L|S=s]$ scales as $\sqrt{s}$,
which implies that subcritical tree components
are not small-world networks.
In the large-$s$ limit,
the distribution of $L/\sqrt{s}$ converges to
a Rayleigh distribution,
whose scale parameter $\sigma$ is determined by the variance of the 
excess-degree distribution.

The paper is organized as follows. 
In Sec. II we review the main properties of configuration-model networks
and derive useful results for the specific degree distributions that are studied in this paper.
In Sec. III we derive a closed-form expression for the DSPL 
of subcritical configuration-model networks. 
In Sec. IV we consider the size distribution of the finite tree components
in subcritical configuration-model networks.
In Sec. V we use the Lagrange inversion method to obtain the distribution 
$P(L=\ell | S=s)$
on trees of a given size $s$ in a class of subcritical configuration-model networks
whose degree distributions belong to the natural exponential family of discrete distributions.
In Sec. VI we consider the relation between our results 
and the theory of simply generated trees and continuum random trees. 
The results are discussed in Sec. VII and summarized in Sec. VIII. 
In Appendix A we discuss the concept of sufficient statistic and introduce the natural exponential family
of discrete distributions.
In Appendix B we briefly review the Lagrange inversion theorem.
In Appendix C we present a mathematical identity which is used in the derivation of the
closed-form expression for $P(L=\ell | S=s)$.
In Appendix D we derive the moderate-distance asymptotics 
used in Sec. VI.

\section{Configuration-model networks}

The configuration model is an ensemble 
of uncorrelated random networks
whose degree sequences are drawn from
a given degree distribution $P(K=k)$
\cite{Bollobas1980,Molloy1995,Molloy1998,Newman2001}.
These  networks are simple graphs in the sense that
each pair of nodes is connected by at most a single edge
and there are no self-loops.
The support of the degree distribution
of random networks is often bounded from below
by $k_{\rm min} \ge 1$ such that $P(K=k)=0$
for $0 \le k \le k_{\rm min}-1$,
with nonzero values of
$P(K=k)$ only for
$k \ge k_{\rm min}$.
For example, the commonly used choice of $k_{\rm min}=1$
eliminates the possibility of isolated nodes. 
Choosing $k_{\rm min}=2$ also eliminates the leaf nodes.
One may also control the upper bound by imposing
$k \le k_{\rm max}$.
This may be important in the case of finite networks
with heavy-tailed degree distributions  
such as power-law distributions.
The configuration-model network ensemble is a maximum entropy ensemble
under the condition that the degree distribution $P(K=k)$ is imposed
\cite{Molloy1995,Molloy1998,Newman2001}.
Here we focus on the case of undirected networks.

To calculate the moments of the degree distribution
$P(K=k)$ we use the generating function 

\begin{equation}
G_0(z) = \sum_{k=0}^{\infty} z^k P(K=k).
\label{eq:G0z0}
\end{equation}

\noindent
The mean degree is given by

\begin{equation}
\langle K \rangle = \frac{d}{dz} G_0(z) \bigg\vert_{z=1}.
\label{eq:Kav1}
\end{equation}

\noindent
The second moment is given by

\begin{equation}
\langle K^2 \rangle =
\frac{d^2}{dz^2} G_0(z) \bigg\vert_{z=1} 
+
\frac{d}{dz} G_0(z) \bigg\vert_{z=1}.
\label{eq:K2mean}
\end{equation}

\noindent
In the analysis of structural and dynamical properties of configuration-model networks
it is often useful to sample nodes via a random edge.
In this process one selects a random edge and chooses randomly one of the
two end-nodes connected to this edge.
The degree distribution of nodes selected via a random edge is given by

\begin{equation}
\widetilde P(K=k) = \frac{k}{\langle K \rangle} P(K=k).
\end{equation}

\noindent
For a node reached via a random edge, one can define the excess-degree
$K_{\rm ex}$, which is the number of additional edges of the node apart from
the edge via which the node was selected.
The excess-degree distribution is given by

\begin{equation}
P(K_{\rm ex}=k) = \widetilde P(K=k+1).
\label{eq:Kex0}
\end{equation}

\noindent
The generating function of the excess-degree distribution is thus

\begin{equation}
G_1(z)
=
\sum_{k=0}^{\infty}z^k P(K_{\rm ex}=k)
\label{eq:G1z0ex}
\end{equation}

\noindent
The mean excess-degree is given by

\begin{equation}
\langle K_{\rm ex} \rangle =
\frac{d}{dz} G_1(z) \bigg\vert_{z=1},  
\label{eq:Kex}
\end{equation}

\noindent
which yields

\begin{equation}
\langle K_{\rm ex} \rangle =
\frac{ \langle K^2 \rangle }{ \langle K \rangle } - 1.
\label{eq:Kex2}
\end{equation}

According to the Molloy-Reed criterion \cite{Molloy1995,Molloy1998},
the percolation threshold takes place where 

\begin{equation}
\langle K_{\rm ex} \rangle = 1.
\label{eq:Kexeq1}
\end{equation}

Below we focus on configuration-model networks with negative-binomial and
binomial degree distributions, which belong to the natural exponential
family of distributions.
The negative-binomial distribution exhibits two different limits
in which it is reduced to a Poisson distribution and to
an exponential distribution.

Consider a configuration-model network with a 
negative-binomial degree distribution
of the form

\begin{equation}
P(K=k) 
= 
\binom{k+r-1}{k}  ( 1 - a )^{r} a^{k},
\label{eq:PKkNB1}
\end{equation}

\noindent 
where $r > 0$ is the shape parameter and $0 < a < 1$ is the exponential decay parameter. 
For noninteger values of $r$, the binomial coefficient in
Eq. (\ref{eq:PKkNB1}) is understood in its generalized sense 
\cite{Olver2010},
namely using Gamma functions

\begin{equation}
\binom{k+r-1}{k}
=
\frac{\Gamma(k+r)}{\Gamma(r)\Gamma(k+1)}.
\label{eq:GeneralizedBinomial}
\end{equation}

Using Eq. (\ref{eq:Kex0}), it is found that the excess-degree
distribution in the negative-binomial case is itself a negative-binomial distribution, 
namely

\begin{equation}
P(K_{\rm ex}=k)
=
\binom{k+r}{k}
(1-a)^{r+1}a^k,
\label{eq:ExcessNB}
\end{equation}

\noindent
for $k\geq0$. 
More specifically, if the degree $K$ is negative-binomially distributed with parameters $(r,a)$,
then $K_{\rm ex}$ is negative-binomially distributed with parameters $(r+1,a)$.

For $r=1$ the negative-binomial distribution is reduced to
a discrete exponential distribution of the form

\begin{equation}
P(K=k) = (1-a) a^k.
\label{eq:PKkexp1}
\end{equation}

\noindent
In the limit of $r \rightarrow \infty$ 
and 
$a \rightarrow 0$, such that $c=ra$,
the negative-binomial distribution converges to a Poisson distribution
of the form

\begin{equation}
P(K=k) = \frac{ e^{-c} c^k }{k!}.
\label{eq:PKkPoisson}
\end{equation}

The negative-binomial distribution may also be written in the form

\begin{equation}
P (K=k) = \binom{k+r-1}{k} \exp\left[ k \ln  a  + r \ln(1-a) \right],
\label{eq:PKkNB2}
\end{equation}

\noindent 
which manifestly satisfies the conditions of
the natural exponential family (NEF) of distributions
\cite{Morris1983}
(See Appendix A).

Inserting $P(K=k)$ from Eq. (\ref{eq:PKkNB1}) into Eq. (\ref{eq:G0z0})
and carrying out the summation,
we obtain the generating function

\begin{equation}
G_0(z) =\left( \frac{1-a}{1-az} \right)^r,
\label{eq:G0zNB}
\end{equation}

\noindent  
Inserting $P(K_{\rm ex}=k)$ from Eq. (\ref{eq:ExcessNB}) into Eq. (\ref{eq:G1z0ex}),
we obtain

\begin{equation}
G_1(z) =\left( \frac{1-a}{1-az} \right)^{r+1}\ .
\label{eq:G1zNB}
\end{equation}

\noindent
Inserting $G_0(z)$ from Eq. (\ref{eq:G0zNB}) into Eq. (\ref{eq:Kav1})
and carrying out the differentiation,
we obtain

\begin{equation}
\langle K \rangle  = \frac{ra}{1-a}. 
\label{eq:KmeanNB} 
\end{equation}

\noindent
Inserting $G_0(z)$ from Eq. (\ref{eq:G0zNB}) into Eq. (\ref{eq:K2mean})
and carrying out the differentiations,
we obtain
 
\begin{equation}
\langle K^2\rangle  = \frac{ra(ra+1)}{(1-a)^2} \ . 
\label{eq:K2meanNB}
\end{equation}

\noindent
Inserting $\langle K \rangle$ from Eq. (\ref{eq:KmeanNB}) and 
$\langle K^2 \rangle$ from Eq. (\ref{eq:K2meanNB}) into Eq. (\ref{eq:Kex}),
we obtain

\begin{equation}
\langle K_\text{ex} \rangle = \frac{(r+1)a}{1-a} .
\label{eq:KexNB}
\end{equation}

\noindent 
Using the Molloy-Reed criterion, expressed by Eq. (\ref{eq:Kexeq1}),
it is found that
for a configuration-model network with a negative-binomial
distribution and a given value of the shape parameter $r$,
the percolation transition takes place at

\begin{equation}
a_c = \frac{1}{r+2}.
\label{eq:a}
\end{equation}

\noindent
Inserting $a_c$ from Eq. (\ref{eq:a}) into Eq. (\ref{eq:KmeanNB}),
it is found that the mean degree at the percolation threshold 
is given by

\begin{equation}
\langle K \rangle_c = \frac{ r }{ r+1 }.
\label{eq:KcNB}
\end{equation}

\noindent
The negative-binomial, exponential, and Poisson results considered above
all belong to the same branch of the natural exponential family.
The discussion in Appendix A suggests a complementary test of the
parameter-independence mechanism: the binomial distribution with fixed
maximum degree $m$ is the other canonical discrete NEF family.
We therefore aim at obtaining $P(L=\ell\mid S=s)$ in
closed-form for this bounded-degree ensemble. As shown below, the
parameter $p$ again cancels completely at fixed $s$, yielding a second
exact family.

Consider the binomial degree distribution

\begin{equation}
P(K=k)
=
\binom{m}{k}p^k(1-p)^{m-k},
\label{eq:BinomialDegree}
\end{equation}

\noindent
where $m \geq 2$ is a fixed integer and $0<p<1$.
The generating function $G_0(z)$, obtained from 
Eq. (\ref{eq:G0z0}), is given by

\begin{equation}
G_0(z)=(1-p+pz)^m,
\label{eq:G0zB}
\end{equation}

\noindent
and the generating function $G_1(z)$,
obtained from Eq. (\ref{eq:G1z0ex}),
is given by

\begin{equation}
G_1(z)=(1-p+pz)^{m-1}.
\label{eq:G1zB}
\end{equation}

\noindent
Comparing $G_0(z)$ and $G_1(z)$, it follows that the excess-degree 
is also distributed binomially, but with parameters $m-1$ and $p$. 
Hence, the mean degree is simply 

\begin{equation}
\langle K \rangle = mp, 
\label{eq:KmB}
\end{equation}

\noindent
and similarly the mean excess-degree is given by

\begin{equation}
\langle K_{\rm ex}\rangle=(m-1)p.
\label{eq:KexB}
\end{equation}

\noindent
Therefore, the subcritical regime is defined by 
$\langle K_{\rm ex}\rangle=(m-1)p<1$.
This implies that for $m>2$ the percolation threshold is

\begin{equation}
p_c= \frac{1}{m-1}, 
\label{eq:PcB}
\end{equation}

\noindent
while for $m=2$ the critical point is reached
right at the boundary $p=1$.
Inserting $p_c$ from Eq. (\ref{eq:PcB}) into Eq. (\ref{eq:KmB}),
it is found that at the percolation threshold the mean degree is

\begin{equation}
\langle K \rangle_c = \frac{m}{m-1}.
\label{eq:KcB}
\end{equation}

Interestingly, for all the degree distributions considered explicitly in 
the analytical calculations below, the mean excess-degree satisfies the equality

\begin{equation}
\langle K_{\rm ex} \rangle = \frac{ \langle K \rangle }{ \langle K \rangle_c }.
\label{eq:KexKKc}
\end{equation}

\noindent
For example, in the case of the negative-binomial distribution, this relation
can be verified by inserting $\langle K \rangle$ from Eq. (\ref{eq:KmeanNB})
and $\langle K \rangle_c$ from Eq. (\ref{eq:KcNB}) into the right-hand side of
Eq. (\ref{eq:KexKKc}). Indeed, the ratio is equal to $\langle K_{\rm ex} \rangle$,
given by Eq. (\ref{eq:KexNB}).

\section{The distribution of shortest path lengths}

We now seek to express the probability 
$P(L = \ell \mid L < \infty)$ 
in terms of the degree distribution $P(K = k)$.
In the special case of a subcritical ER network
the DSPL is given by
Eq. (\ref{eq:PLell}).
This result can be extended to the subcritical regime of configuration-model networks with 
any degree distribution.
In the following, we consider the large-network limit at fixed subcritical degree distribution, 
in which the local neighborhood of a randomly selected node is asymptotically tree-like.
To this end, consider the shell structure around a random node.
The expected number of nodes in the first shell, at distance
$\ell=1$, is $N_1=\langle K\rangle$.
Upon following an edge to a new node, the expected number of additional
edges available for continuing the path is
$\langle K_{\rm ex}\rangle$. Thus, the expected number of nodes in the
second shell is
$N_2=\langle K\rangle\langle K_{\rm ex}\rangle$.
Proceeding recursively to successive shells, one obtains, for
$\ell\geq1$,

\begin{equation}
N_{\ell}
=
\langle K\rangle
\langle K_{\rm ex}\rangle^{\ell-1}.
\label{eq:NL1}
\end{equation}

\noindent
Thus, the probability that a pair of random nodes will be at a distance $\ell$
from each other is given by

\begin{equation}
P(L=\ell)
=
\frac{N_\ell}{N-1}.
\label{eq:PLunconditional}
\end{equation}

\noindent
Summing over all finite distances, the probability that a pair of random nodes
belong to the same tree component is given by

\begin{equation}
P(L<\infty)
=
\frac{1}{N-1}
\sum_{\ell=1}^{\infty}N_\ell.
\label{eq:Pconnected1}
\end{equation}

\noindent
Using Eq. (\ref{eq:NL1}) and the fact that
$\langle K_{\rm ex}\rangle<1$, 
the sum of the geometric series is given by

\begin{equation}
P(L<\infty)
=
\frac{\langle K\rangle}
{(N-1)\left(1-\langle K_{\rm ex}\rangle\right)}.
\label{eq:Pconnected2}
\end{equation}

\noindent
Thus, the conditional probability that a pair of random nodes that reside
on the same tree component are at a distance $\ell$ from each other
is given by

\begin{equation}
P(L=\ell\mid L<\infty)
=
\frac{P(L=\ell)}{P(L<\infty)}
\label{eq:PL1}
\end{equation}

\noindent
Inserting $N_{\ell}$ from Eq.~(\ref{eq:NL1}) into
Eq. (\ref{eq:PL1}), we obtain

\begin{equation}
P(L=\ell\mid L<\infty)
=
\left(1-\langle K_{\rm ex}\rangle\right)
\langle K_{\rm ex}\rangle^{\ell-1}.
\label{eq:PL2}
\end{equation}

\noindent
A notable consequence is that  
$P(L=\ell\mid L<\infty)$
has a universal one-parameter
form within the configuration-model ensemble. In particular, two networks with different
degree distributions but the same value of $\langle K_{\rm ex} \rangle$ 
have the same distribution
$P(L = \ell | L < \infty)$. 
Thus, at this level, the detailed form of the degree distribution enters only through
the mean excess-degree.

\begin{figure}
\centering
\includegraphics[width=0.325\textwidth]{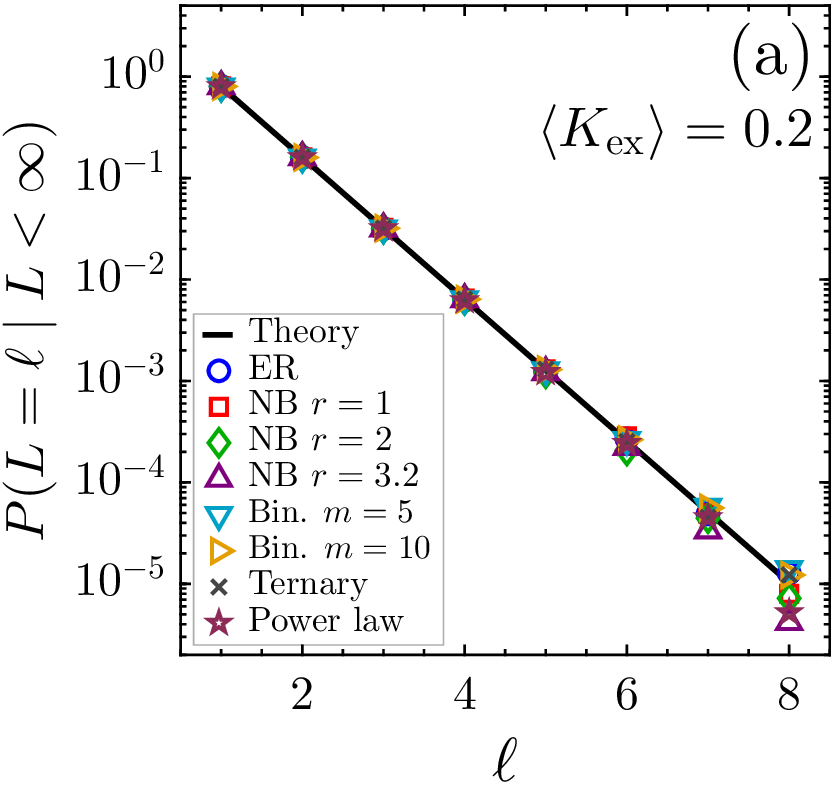}\hfill
\includegraphics[width=0.325\textwidth]{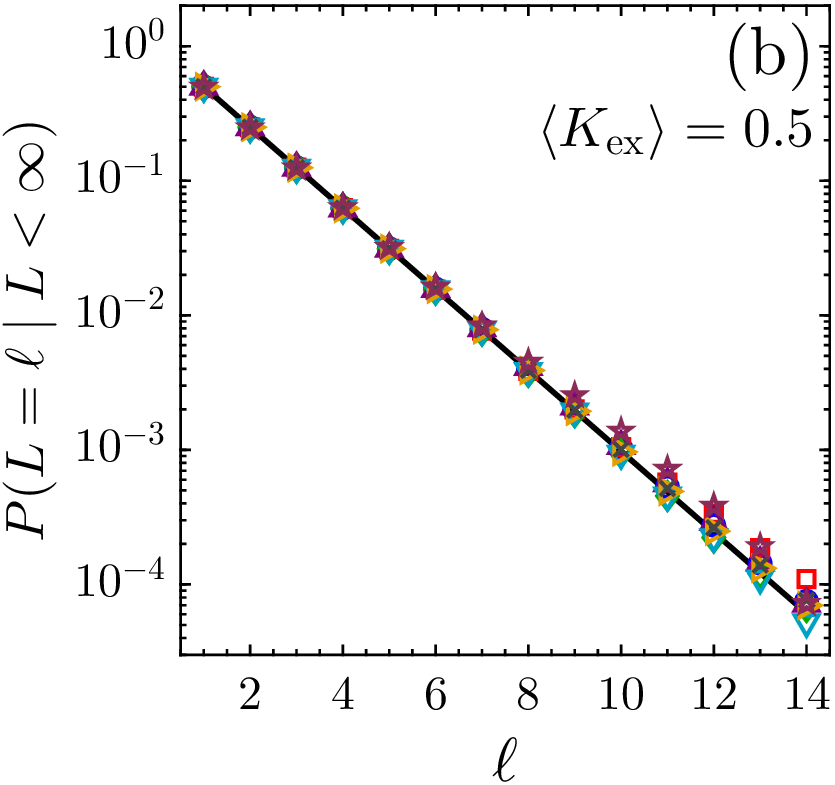}\hfill
\includegraphics[width=0.325\textwidth]{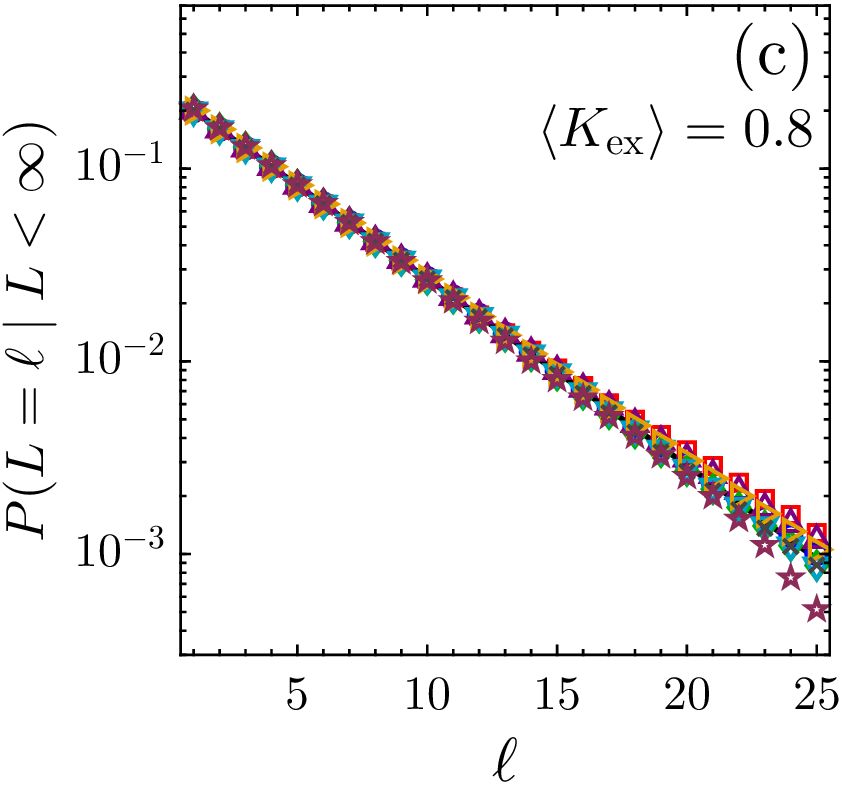}
\caption{
Simulation results (symbols) for
the DSPL of subcritical configuration-model networks
with different degree distributions,
whose mean excess-degree is given by:
(a) $\langle K_{\rm ex}\rangle=0.2$;
(b) $\langle K_{\rm ex}\rangle=0.5$; and
(c) $\langle K_{\rm ex}\rangle=0.8$.
The simulation results are in very good agreement with 
the analytical results (dashed line), obtained from Eq. (\ref{eq:PL2}).
All the simulated networks are of size
$N=10^6$, and the results are averaged over ten independent
realizations for each degree distribution. 
}
\label{fig:1}
\end{figure}

In Fig. \ref{fig:1} we present
simulation results (symbols) for the distribution 
$P(L=\ell | L < \infty)$
in random networks with different degree distributions
whose mean excess-degree is
(a) $\langle K_{\rm ex} \rangle = 0.2$;
(b) $\langle K_{\rm ex} \rangle = 0.5$;
and
(c) $\langle K_{\rm ex} \rangle = 0.8$.
For each value of
$\langle K_{\rm ex} \rangle$
the data points obtained for the different degree distributions
collapse onto a common curve,
apart from some deviations in the large-distance limit.
This indicates that the distribution
$P(L=\ell | L < \infty)$
primarily depends on the mean excess-degree
$\langle K_{\rm ex} \rangle$
rather than on the detailed form of the degree distribution.
Moreover, the simulation results are in very good agreement
with the analytical results (dashed lines), obtained from Eq. (\ref{eq:PL2}).

More specifically, the simulation results in Fig. \ref{fig:1} are presented for
ER networks ($\circ$), configuration-model networks with negative-binomial (NB)
degree distributions with 
$r=1$ ($\square$),
$r=2$ ($\diamond$)
and 
$r=3.2$ ($\triangle$), 
configuration-model networks with binomial degree distributions with 
$m=5$ ($\triangledown$)
and 
$m=10$ ($\triangleright$), 
a configuration-model network with a ternary degree distribution 
consisting of nodes of degrees  $k =1$, $k=2$ and $k=3$, 
and a configuration-model network with a power-law degree
distribution of the form $P(K=k) \sim k^{-\gamma}$ for $1 \le k \le 30$
with (a) $\gamma = 4.44$; (b) $\gamma = 3.72$; and (c) $\gamma = 3.39$
(which are the values of $\gamma$ that yield 
$\langle K_{\rm ex} \rangle = 0.2$, $0.5$ and $0.8$, respectively).
The simulation results 
were obtained for 
networks of size $N = 10^6$. Each data point was averaged over 
ten independent network instances.
For the ternary network ensemble we
used the parameterization of 
$P(K = 1) = 1 - 2q$ 
and 
$P(K = 2) = P(K = 3) = q$, 
with 
$q = \langle K_{\rm ex} \rangle/ (8 - 3 \langle K_{\rm ex} \rangle)$.

The largest visible finite-size departure occurs in the far tail of the truncated power-law
case at $\langle K_{\rm ex} \rangle  = 0.8$, 
where rare large components have the strongest influence on the
pair-weighted distance distribution.

Using Eq. (\ref{eq:PL2}) it is found that the mean 
distance between pairs of nodes that reside on the same tree component is
given by

\begin{equation}
{\mathbb E}[ L | L < \infty] = \frac{ 1 }{ 1 - \langle K_{\rm ex} \rangle }.
\label{eq:EL1}
\end{equation}

\noindent
The variance of the DSPL of pairs of nodes that reside on the same tree component
is given by

\begin{equation}
{\rm Var}(L|L<\infty) = \frac{ \langle K_{\rm ex} \rangle }{ (1 - \langle K_{\rm ex} \rangle)^2 }.
\label{eq:VL1}
\end{equation}

\noindent
Thus, both cumulants are finite throughout the subcritical regime.
As the percolation threshold is approached from below,
$\langle K_{\rm ex}\rangle\rightarrow1^{-}$, the mean diverges as
$(1-\langle K_{\rm ex}\rangle)^{-1}$, while the variance diverges as
$(1-\langle K_{\rm ex}\rangle)^{-2}$.
Interestingly, the divergences are characterized by the same 
critical exponents as in the ER case \cite{Katzav2018,Budnick2023}
suggesting universality within configuration-model networks.

In the special case of an ER network the mean excess-degree satisfies
$\langle K_{\rm ex} \rangle = c$.
As a result, Eq. (\ref{eq:PL2}) is reduced to the form of Eq. (\ref{eq:PLell}).
For the negative-binomial and binomial degree distributions considered above, as well as their Poisson limit, one can
use Eq. (\ref{eq:KexKKc})
and obtain

\begin{equation}
P(L=\ell | L < \infty) = \left(1 -  \frac{ \langle K \rangle}{ \langle   K  \rangle_c} \right) 
\left( \frac{ \langle K  \rangle }{ \langle K \rangle_c } \right)^{\ell-1},
\label{eq:PL3}
\end{equation}

\section{The distribution of tree sizes}

In the subcritical regime, a configuration-model network consists of 
finite tree components, whose sizes do not scale with the network size $N$. 
In fact, components containing cycles may exist in finite networks, but they 
are asymptotically negligible in the large-$N$ limit. 
Let $S$ denote the size of a tree component sampled 
uniformly from an ensemble of tree components, 
and let $P(S=s)$ denote its size distribution.
When trees are sampled via a random node, the probability
of each tree to be sampled is proportional to its size $S$.
Therefore, the distribution of sizes of trees that are sampled
via a random node is given by 

\begin{equation}
\widetilde P(S=s) = \frac{s}{\langle S \rangle} P(S=s),
\label{eq:wtPS1}
\end{equation}

\noindent
where $\langle S \rangle = \sum\limits_{s=1}^{\infty} s P(S=s)$ is the mean tree size.
The distribution $\widetilde P(S=s)$ can be obtained 
using a generating-function formalism 
(Eq. (12.133) in Ref. \cite{Newman2018}),
which yields

\begin{equation}
\widetilde {P}(S=s) = \frac{\langle K\rangle}{(s-1)!} 
\left\{ \frac{d^{s-2}}{dz^{s-2}} 
\left[ G_1(z) \right]^s\right\} \Bigg\vert_{z=0} ,
\label{eq:wtPSs1}
\end{equation}

\noindent 
where $G_1(z)$ is given by Eq. (\ref{eq:G1z0ex}). 
This expression is valid for $s\geq2$. 
For $s=1$, we have $\widetilde P(S=1)=P(K=0)$. 
Since isolated nodes do not contribute to the distribution of connected pairs, 
they do not enter the subsequent calculations.

Consider a subcritical configuration-model network from which one 
selects two distinct nodes uniformly at random.
In most cases, the two nodes reside on different tree components,
while in some rare cases they reside on the same component.
The distribution of component sizes selected via pairs of random 
nodes that reside on the same tree component is given by

\begin{equation}
\widehat P(S=s) 
= 
\frac{ \binom{s}{2} P(S=s) }{ \left\langle \binom{S}{2} \right\rangle },
\label{eq:whPS1}
\end{equation}

\noindent
where

\begin{equation}
\left\langle \binom{S}{2} \right\rangle =
\sum_{s=2}^{\infty} \binom{s}{2} P(S=s).
\label{eq:mBinom}
\end{equation}

\noindent
Rewriting Eq. (\ref{eq:whPS1}) using Eqs. 
(\ref{eq:wtPS1}) and (\ref{eq:wtPSs1}), we obtain

\begin{equation}
\widehat {P}(S=s)=\frac{\langle S\rangle}{\langle S(S-1)\rangle} 
\frac{\langle K\rangle}{(s-2)!} 
\left\{ \frac{d^{s-2}}{dz^{s-2}} \left[ G_1(z) \right]^s\right\} \Bigg\vert_{z=0} ,
\label{eq:whPSs1}
\end{equation}

\noindent 
where

\begin{equation}
\langle S(S-1)\rangle  
= \sum_{s=2}^\infty s(s-1)P(S=s) 
\label{eq:lS2mSr}
\end{equation}

\noindent
is the second factorial moment of $P(S=s)$.
Expressing the probability $P(S=s)$ in terms of
$\widetilde P(S=s)$,
we obtain

\begin{align}
\langle S(S-1)\rangle 
= 
\langle S\rangle \langle \widetilde {S}-1\rangle .
\label{eq:PSfm}
\end{align}

\noindent 
where
$\langle \widetilde {S} \rangle = \sum\limits_{s=1}^{\infty} s \widetilde P(S=s)$ 
is the mean component size
sampled via a random node. 
In a subcritical configuration-model network with any degree distribution 
$\langle \widetilde {S}\rangle$ 
can be expressed as
(Eq. (12.56) in Ref. \cite{Newman2018})

\begin{equation}
\langle \widetilde {S} \rangle 
= 
1 + \frac{\langle K\rangle}{1-\langle K_{\rm ex} \rangle} ,
\label{eq:lwtSr}
\end{equation}

\noindent 
where 
$\langle K_{\rm ex}\rangle$ 
is given by 
(\ref{eq:Kex}). 
Inserting $\langle \widetilde S \rangle$ from
Eq. (\ref{eq:lwtSr})
into Eq. 
(\ref{eq:PSfm}), 
it is found that

\begin{equation}
\langle S(S-1)\rangle= \frac{\langle S\rangle
\langle K\rangle}{1-\langle K_{\rm ex}\rangle}.
\label{eq:lS2mSr2}
\end{equation}

\noindent 
Inserting $\langle S(S-1) \rangle$ 
from Eq. 
(\ref{eq:lS2mSr2})
into Eq. 
(\ref{eq:whPSs1}), 
we obtain

\begin{equation}
\widehat {P}(S=s)
=
\frac{1 - \langle K_{\rm ex} \rangle}{ (s-2)! } 
\left\{ \frac{d^{s-2}}{dz^{s-2}} 
\left[ G_1(z) \right]^s\right\} \Bigg\vert_{z=0}.
\label{eq:P_hat3}
\end{equation}

For the special case of a negative-binomial degree distribution,
we insert $G_1(z)$ from Eq. (\ref{eq:G1zNB}) into Eq. (\ref{eq:P_hat3})
and obtain

\begin{align}
\left\{ \frac{d^{s-2}}{dz^{s-2}} 
\left[ G_1(z) \right]^s\right\} \Bigg\vert_{z=0} 
=
(1-a)^{(r+1)s}\left[ \frac{d^{s-2}}{dz^{s-2}} 
(1-az)^{-(r+1)s}\right] \Bigg\vert_{z=0} .
\label{eq:dsdz1}
\end{align}

\noindent 
Note that in Eq. \eqref{eq:dsdz1}, we are 
only interested in the behavior of $G_1(z)$ around $z=0$,
where $(1-az)^{-(r+1)s}$ can be expressed in terms of 
the binomial identity

\begin{equation}
(1-x)^{-\alpha}
=
\sum_{n=0}^\infty 
\binom{\alpha+n-1}{n} x^n,
\label{eq:1mxalpha}
\end{equation}

\noindent 
which holds for every $|x|<1$ and 
for any real value of the exponent $\alpha$.
Using Eq. (\ref{eq:1mxalpha})
to rewrite Eq. (\ref{eq:dsdz1}),
we obtain

\begin{equation}
\left\{ \frac{d^{s-2}}{dz^{s-2}} \left[ G_1(z) \right]^s\right\} \Bigg\vert_{z=0}  
=
(s-2)!\binom{(r+2)s-3}{s-2}(1-a)^{(r+1)s}a^{s-2} .
\label{eq:dsdz2}
\end{equation}

\noindent
Inserting the right-hand side of 
Eq. (\ref{eq:dsdz2}) into Eq. (\ref{eq:P_hat3}),
we obtain

\begin{equation}
\widehat P(S=s) = 
( 1 - \langle K_{\rm ex} \rangle )
\binom{(r+2)s-3}{s-2}(1-a)^{(r+1)s}a^{s-2}.
\label{eq:whPSs2}
\end{equation}

\noindent
Inserting $\langle K_{\rm ex} \rangle$ from Eq. (\ref{eq:KexNB}) into 
Eq. (\ref{eq:whPSs2}), 
we obtain the distribution of tree sizes sampled via pairs of random nodes
in configuration-model networks with a negative-binomial degree distribution,
which is given by

\begin{equation}
\widehat P(S=s) = 
[1 - (r+2)a ] 
 \binom{(r+2)s-3}{s-2}
(1-a)^{(r+1)s - 1}  a^{s-2}
\label{eq:whPSs3}
\end{equation}

\noindent
Specializing to the case of $r=1$ in 
Eq. (\ref{eq:whPSs3}), 
we obtain
the distribution of tree sizes in a configuration-model
network with an exponential degree distribution,
which is given by

\begin{equation}
\widehat P(S=s) = 
(1 - 3 a )
\binom{ 3 s-3}{s-2}
(1-a)^{ 2 s - 1}  a^{s-2}.
\label{eq:whPSs5}
\end{equation}

\noindent
Using Eq. (\ref{eq:P_hat3}) together with
Eq. (\ref{eq:G1zB}), we obtain
the distribution of tree sizes in a configuration-model
network with a binomial degree distribution,
which is given by

\begin{equation}
\widehat P(S=s)
=
[1-(m-1)p]
\binom{(m-1)s}{s-2}
p^{s-2}(1-p)^{(m-2)s+2}.
\label{eq:BinomialSize}
\end{equation}

\section{The distribution of shortest path lengths on trees of a given size}

Below we calculate 
the conditional distribution
$P(L=\ell | S=s)$ 
of shortest path lengths
between pairs of distinct nodes that reside on the same
tree component of size $s$ in a subcritical configuration-model network.
To this end, we use the law of total probability,
which is given by

\begin{equation}
\sum_{s=2}^\infty P(L=\ell | S=s)
\widehat{P}(S=s) = P(L=\ell | L<\infty)\ .
\label{eq:sumPLell}
\end{equation}

\noindent
This law presents the overall DSPL of a subcritical configuration-model network,
denoted by $P(L=\ell | L < \infty)$,
as a linear combination 
of the conditional distributions $P(L=\ell | S=s)$
of shortest path lengths on tree components of size $s$.
The weight of trees of size $s$ in the linear combination is
given by $\widehat P(S=s)$, which is essentially the fraction of
pairs of nodes that reside on the same tree component of size $s$
among all the pairs of nodes that reside on the same tree component.
Inserting $P(L=\ell | L < \infty)$ from Eq. (\ref{eq:PL2}) and 
$\widehat P(S=s)$ from Eq. (\ref{eq:P_hat3})
into Eq. (\ref{eq:sumPLell}), 
we obtain

\begin{equation}
\sum_{s=2}^\infty \frac{1}{(s-2)!}
P(L=\ell\mid S=s)  
\left\{ \frac{d^{s-2}}{dz^{s-2}} \left[ G_1(z) \right]^s\right\} \Bigg\vert_{z=0} 
= 
\langle K_\text{ex}\rangle^{\ell-1}.
\label{eq:sumPLell2}
\end{equation}

It is useful to note
a simple exact property that holds for every tree of size $s$,
independently of the network ensemble from which the tree was sampled.
A tree of size $s$ contains exactly $s-1$ edges, while the total
number of unordered pairs of distinct nodes is $\binom{s}{2}$.
Therefore, the probability that two uniformly selected nodes
in a tree of size $s$ are
nearest neighbors is

\begin{equation}
P(L=1\mid S=s)
=
\frac{s-1}{\binom{s}{2}}
=
\frac{2}{s}.
\label{eq:UniversalNearestNeighbor}
\end{equation}

\noindent
Equation (\ref{eq:UniversalNearestNeighbor}) is thus a universal
constraint on the conditional DSPL,
which is independent of the degree distribution of the subcritical
configuration-model network from which the trees of size $s$ 
were extracted.

We now turn to the full
conditional distribution.
The key idea behind the analysis presented below is that, for the degree distributions
considered here, $P(L=\ell\mid S=s)$ is independent of the parameter
that controls the mean degree of the ambient network. This property,
discussed in Appendix A in the context of the natural exponential
family, enables us to extract the conditional DSPL from
Eq. (\ref{eq:sumPLell2}).
For a given degree distribution, we first write
Eq. (\ref{eq:sumPLell2}) explicitly in terms of the relevant parameter
and introduce a convenient auxiliary variable in which both sides can
be expanded as power series. 
Equating coefficients on both sides yields the conditional distribution
$P(L=\ell\mid S=s)$.
We apply this procedure first to the exponential and negative-binomial
families, obtain the Poisson result as a limiting case of the latter,
and finally apply the same approach to the binomial family.

\subsection{The exponential degree distribution}

Consider a configuration-model network with an exponential degree
distribution, given by Eq. (\ref{eq:PKkexp1}).
To utilize Eq. (\ref{eq:sumPLell}), 
we need closed-form expressions for the distributions
$\widehat P(S=s)$  
and  
$P(L=\ell | L < \infty)$ 
in subcritical configuration-model networks with
an exponential degree distribution.
Inserting 
$\langle K_{\rm ex} \rangle$ 
from 
Eq. (\ref{eq:KexNB}) into Eq. (\ref{eq:PL2}),
we obtain

\begin{equation}
P(L=\ell | L < \infty) = 
\left( 1 - \frac{2a}{1-a} \right) 
\left( \frac{2a}{1-a} \right)^{\ell - 1}.
\label{eq:PLell4}
\end{equation}

\noindent
Inserting $\widehat P(S=s)$ from Eq. (\ref{eq:whPSs5})
and $P(L=\ell | L<\infty)$ from Eq. (\ref{eq:PLell4})
into Eq. (\ref{eq:sumPLell}), we obtain

\begin{equation}
\sum_{s=2}^\infty 
P(L=\ell\mid S=s)
\binom{ 3 s-3}{s-2}
(1-a)^{ 2 s }  a^{s-2} 
= 
\left( \frac{2a}{1-a} \right)^{\ell - 1}.
\label{eq:sumPLell6}
\end{equation}

\noindent
The parameter $a$ in Eq. (\ref{eq:sumPLell6}) can be expressed in terms
of the mean degree $c=\langle K \rangle$ by inverting
Eq. (\ref{eq:KmeanNB}) in the special case of $r=1$.
This yields

\begin{equation}
a = \frac{c}{1 + c}.
\label{eq:a2}
\end{equation}

\noindent
Inserting the parameter $a$ from 
Eq. (\ref{eq:a2}) into Eq. (\ref{eq:sumPLell6})
and rearranging terms, we obtain

\begin{equation}
\sum_{s=2}^\infty 
P(L=\ell\mid S=s)
\binom{ 3 s-3}{s-2}
\left[ \frac{c}{(1+c)^3} \right]^{s-1}
= 
2^{\ell-1} \left(c^{\ell} + c^{\ell+1} \right).
\label{eq:sumPLell7}
\end{equation}

\noindent
In the analysis below it will be 
convenient to use the variable

\begin{equation}
u = \frac{c}{(1+c)^3},
\label{eq:u2}
\end{equation}

\noindent
and to express the parameter $c$ in terms of $u$,
by the function $c = c(u)$ that solves Eq. (\ref{eq:u2})
and satisfies $c(0)=0$.
Changing variables, we obtain

\begin{equation}
\sum_{s=2}^\infty 
P(L=\ell\mid S=s)
\binom{ 3 s-3}{s-2}
u^{s-1}
= 
2^{\ell-1} \left\{ c(u)^{\ell} + c(u)^{\ell+1} \right \}.
\label{eq:sumPLell8}
\end{equation}

\noindent
Comparing the coefficients of powers of $u$ on both sides,
we extract the conditional DSPL, which is given by

\begin{equation}
P(L=\ell | S=s) 
= 
\frac{2^{\ell-1}}{ \binom{3s-3}{s-2} } 
[u^{s-1}] \left\{ c(u)^{\ell} + c(u)^{\ell+1} \right\},
\label{eq:PLellSs}
\end{equation}
 
\noindent
where $[u^n]$ is the series coefficient operator \cite{Gessel2016,Flajolet2009}.
Using the Lagrange inversion theorem (Appendix B), 
we express this operator in the form

\begin{equation}
[ x^n ] c^{\ell}(x) = \frac{\ell}{n} [t^{n-\ell}] 
\left\{ \left( \frac{t}{u(t)} \right)^n \right\}.
\label{eq:xn1}
\end{equation}

\noindent
Inserting 

\begin{equation}
u(t) = \frac{t}{(1+t)^3}
\label{eq:ut}
\end{equation}

\noindent
into Eq. (\ref{eq:xn1}), 
we obtain

\begin{equation}
[x^n]c^{\ell}(x) = \frac{\ell}{n} [t^{n-\ell}] \left\{ (1+t)^{3n} \right\}.
\label{eq:xn2}
\end{equation}

\noindent
Using the binomial expansion of 
$(1+t)^{3n}$, 
we obtain

\begin{equation}
[x^n]c^{\ell}(x) = 
\left\{ 
\begin{array}{ll}
0 & n < \ell \\
\frac{\ell}{n} \binom{3n}{n-\ell} & n \ge \ell.
\end{array}
\right.
\label{eq:xn3}
\end{equation}

\noindent
Inserting 
$[x^n]c^{\ell}(x)$ 
from Eq. (\ref{eq:xn3}) into Eq. (\ref{eq:PLellSs}),
we obtain the conditional distribution of shortest path lengths
on tree components of size $s$
extracted from subcritical configuration-model networks with
an exponential degree distribution,
which is given by

\begin{equation}
P(L=\ell\mid S=s) 
= 
2^{\ell-1} \frac{\binom{3s-3}{s-1-\ell}}{\binom{3s-3}{s-2}} 
\frac{3\ell+1}{2s+\ell-1},
\label{eq:PLellSs2}
\end{equation}

\noindent
where $1 \le \ell \le s-1$.

\begin{figure}
\begin{center}
\includegraphics[width=0.325\textwidth]{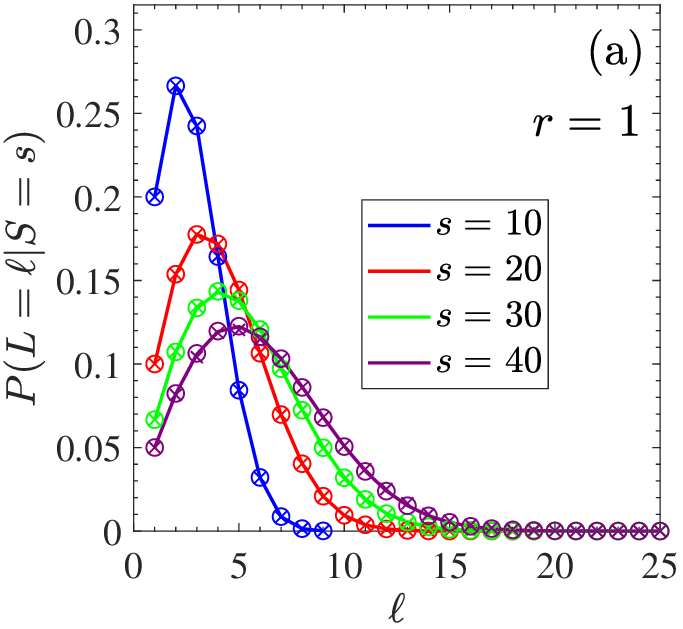}\hfill
\includegraphics[width=0.325\textwidth]{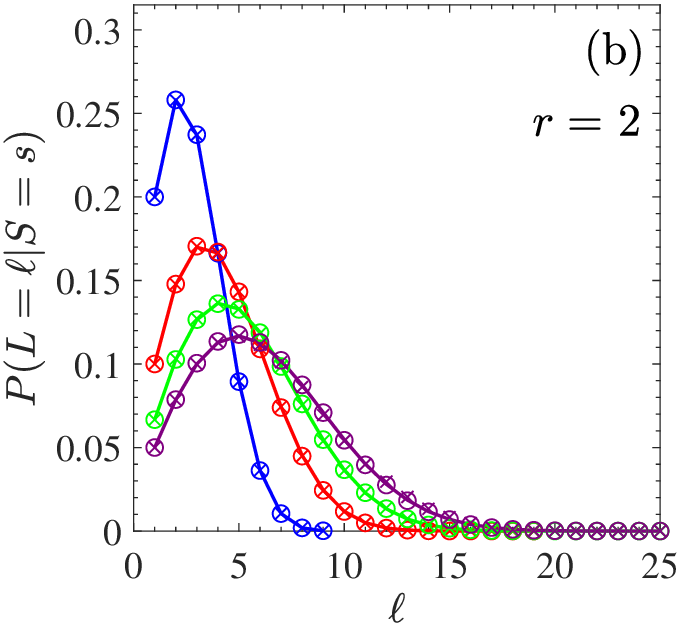}\hfill
\includegraphics[width=0.325\textwidth]{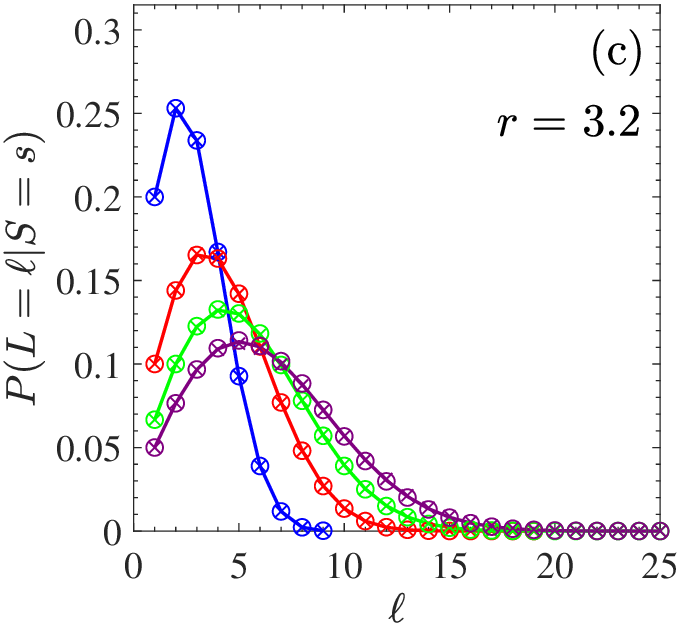}
\end{center}
\caption{
Analytical results (solid lines) 
for the conditional DSPL on trees of a given size 
$s=10$, $20$, $30$ and $40$ (from top to bottom on the left-hand side) 
in subcritical configuration model networks with a negative-binomial degree distribution,
in which (a) $r=1$; (b) $r=2$; and (c) $r=3.2$.
The analytical results,
obtained from Eq. (\ref{eq:PLellSs2}) for Fig. \ref{fig:2}(a)
and from Eq. (\ref{eq:rell1}) for Figs. \ref{fig:2}(b) and \ref{fig:2}(c),
are in very good agreement with the results obtained
from computer simulations ($\circ$).
}
\label{fig:2}
\end{figure}

In Fig. \ref{fig:2}(a) we present
analytical results (solid lines) for the 
conditional distribution $P(L=\ell | S=s)$
on trees of a given size $s=10$, $20$, $30$ and $40$
(from top to bottom on the left-hand side) in subcritical
configuration-model networks with an exponential degree distribution
(namely, a negative-binomial degree distribution with $r=1$).
The analytical results,
obtained from Eq. (\ref{eq:PLellSs2}),
are in very good agreement with the results obtained
from computer simulations
($\circ$).

The moment generating function of 
$P(L=\ell | S=s)$ is given by

\begin{equation}
M_{L|S}(z) = 
\sum_{\ell=1}^{s-1} e^{\ell z} P(L=\ell | S=s).
\label{eq:MLSz0}
\end{equation}

\noindent 
Inserting $P(L=\ell | S=s)$ from Eq.  (\ref{eq:PLellSs2}) into Eq. (\ref{eq:MLSz0})
and carrying out the summation, 
we obtain

\begin{equation}
M_{L|S}(z) = \frac{e^z}{2s}\left[ 3\, _2F_1 \left( \left.
\begin{array}{c}
2, 2-s \\
2s+1
\end{array}
\right|  -2 e^z
\right) + \, _2F_1 \left( \left.
\begin{array}{c}
1, 2-s \\
2s+1
\end{array}
\right|  -2 e^z
\right) \right],
\label{eq:MLSzEXP}
\end{equation}

\noindent 
where $_2F_1$ is the hypergeometric function
\cite{Olver2010}.
The mean distance on trees of size $s$ is given by

\begin{equation}
\mathbb{E}[L | S=s] 
=
\frac{\partial M_{L|S}(z)}{\partial z} \Bigg\vert_{z=0}.
\label{eq:ELSs}
\end{equation}

\noindent
Inserting $M_{L|S}(z)$ from 
Eq. (\ref{eq:MLSzEXP}) into Eq. (\ref{eq:ELSs}),
we obtain

\begin{equation}
\mathbb{E}[L\mid S=s]
=
\, _2F_1 \left( \left.
\begin{array}{c}
1, 2-s \\
2s
\end{array}
\right|  -2
\right)\ .
\label{eq:ELSs2}
\end{equation}

To explore the scaling of $\mathbb{E}[L\mid S=s]$ as a function of $s$
in the large-tree limit,
we employ the identity 
(Eq. 15.8.1 from Ref. \cite{Olver2010})

\begin{equation}
\, _2F_1 \left( \left.
\begin{array}{c}
\alpha,\beta \\
\gamma
\end{array}
\right|  z
\right) = 
(1-z)^{-\alpha}\, _2F_1 \left( \left.
\begin{array}{c}
\alpha,\gamma-\beta \\
\gamma
\end{array}
\right|  \frac{z}{z-1}
\right),
\label{eq:2F1a}
\end{equation}

\noindent 
which holds for every 
$\alpha, \beta, \gamma, z \in \mathbb{C}$ 
with $|\text{arg}(1-z)|<\pi$.
Applying this identity to Eq. (\ref{eq:ELSs2}),
we obtain

\begin{equation}
\mathbb{E}[L\mid S=s] = \frac{1}{3}\, _2F_1 \left( \left.
\begin{array}{c}
1, 3s-2 \\
2s
\end{array}
\right|  \frac{2}{3}
\right) .
\label{eq:ELSs3}
\end{equation}

\noindent 
Using the asymptotic expansion of the hypergeometric function with two
large parameters
(Eq. (3.2) from Ref. \cite{Paris2018}), 
we obtain

\begin{equation}
\mathbb{E}[L\mid S=s] \simeq 
\sqrt{  \frac{\pi}{3}}\sqrt{s}
- \frac{4}{9}  
+ 
\frac{ 7 }{72} 
\sqrt{\frac{\pi}{3}} 
\frac{1}{\sqrt{s}}
+ \mathcal{O}\left(\frac{1}{s}\right) .
\label{eq:ELSs4}
\end{equation}

\begin{figure}
\centering
\includegraphics[width=0.325\textwidth]{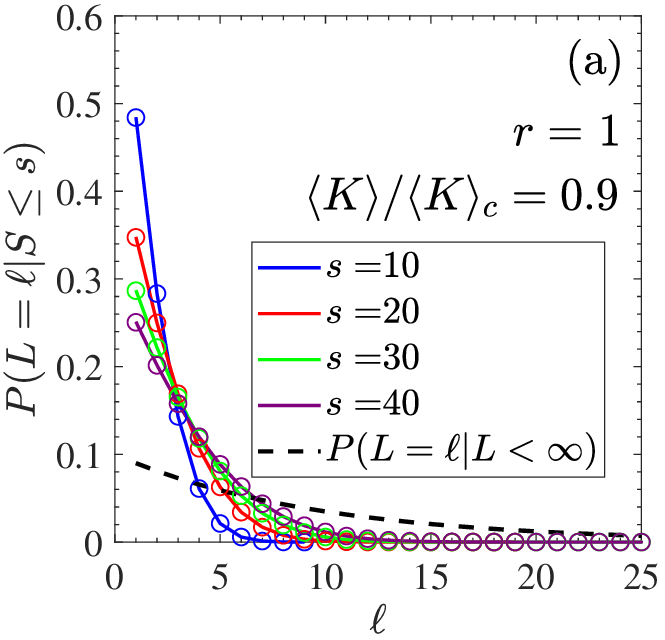}\hfill
\includegraphics[width=0.325\textwidth]{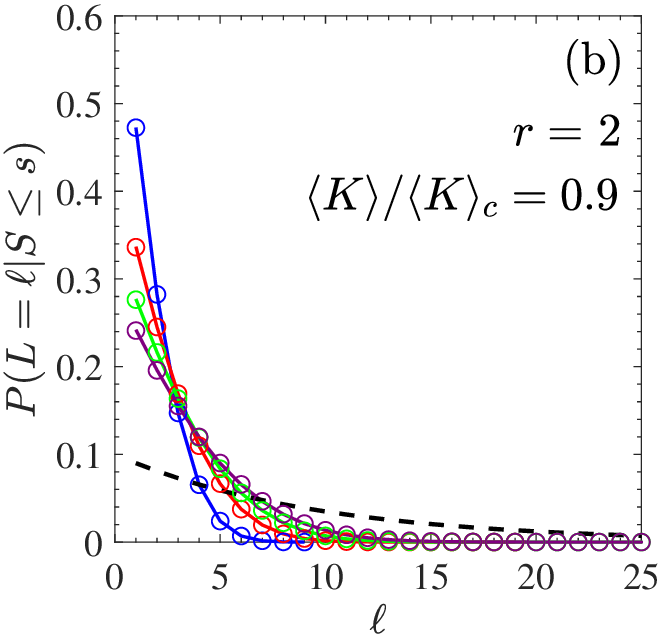}\hfill
\includegraphics[width=0.325\textwidth]{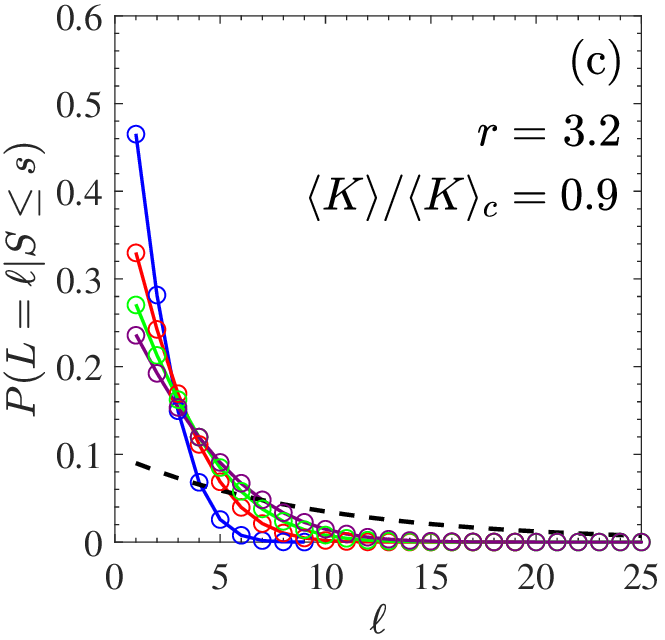}
\caption{
Analytical results (solid lines) for the mean distance 
${\mathbb E}[L|S=s]$
between pairs of nodes
on trees of size $s$ in subcritical configuration model networks
with a negative-binomial degree distribution 
and (a) $r=1$; (b) $r=2$; and (c) $r=3.2$.
The analytical results, 
obtained from Eq. (\ref{eq:ELSs3}) for Fig. \ref{fig:3}(a)
and from Eq. (\ref{eq:ELSNB3}) for Figs. \ref{fig:3}(b) and \ref{fig:3}(c),
are in very good agreement with the
results obtained from computer simulations (symbols) and with 
approximate results  
obtained from Eq. (\ref{eq:ELSs4}) for Fig. \ref{fig:3}(a)
and from Eq. (\ref{eq:ELSNBasympt}) for Figs. \ref{fig:3}(b) and \ref{fig:3}(c).
}
\label{fig:3}
\end{figure}

In Fig. \ref{fig:3}(a) we present analytical results (solid line) for
the mean distance 
${\mathbb E}[L|S=s]$
between pairs of nodes
on trees of size $s$ in subcritical configuration-model networks
with an exponential degree distribution
(namely, a negative-binomial degree distribution with $r=1$). 
The analytical results
obtained from Eq. (\ref{eq:ELSs3})
are in very good agreement with the
results obtained from computer simulations
with $\langle K \rangle /\langle K \rangle_c =0.6$
($\times$)
and 
with $\langle K \rangle /\langle K \rangle_c =0.9$
($\circ$).
Note that the two sets of simulation results coincide,
in agreement with the conclusion that 
$P(L=\ell | S=s)$ is independent of the parameter $a$
of the network from which the trees of size $s$ were extracted.
Moreover, the approximate results, obtained from Eq. (\ref{eq:ELSs4}),
truncated at orders ${\mathcal O}(1)$ 
and 
${\mathcal O}(s^{-1/2})$
are also in very good agreement with the simulation results.

\noindent 
The variance of $P(L=\ell | S=s)$ is given by

\begin{equation}
\text{Var}[L|S=s] 
= 
\left\{\frac{\partial^2 M_{L|S}(z)}{\partial ^2z} 
- \left[\frac{\partial M_{L|S}(z)}{\partial z}\right]^2\right\}\Bigg\vert_{z=0}  
\label{eq:VarLSs}
\end{equation}

\noindent
Inserting $M_{L|S}(z)$ from 
Eq. (\ref{eq:MLSzEXP}) into Eq. (\ref{eq:VarLSs})
and carrying out the differentiations, 
we obtain

\begin{equation}
{\rm Var}[L | S=s] 
=
\frac{2(2s-1)}{3} - 
\, _2F_1 \left[ \left.
\begin{array}{c}
1, 2-s \\
2s
\end{array}
\right|  -2
\right] 
- \left\{ \, _2F_1 \left[ \left.
\begin{array}{c}
1, 2-s \\
2s
\end{array}
\right|  -2
\right] \right\}^2.
\label{eq:VarLSs2}
\end{equation}

\noindent 
Using Eq. (\ref{eq:2F1a}) and  
the asymptotic expansion of the hypergeometric function with two large parameters,
(Eq. (3.2) in Ref. \cite{Paris2018}), 
we obtain the large-$s$ expansion
for the variance, which is given by

\begin{equation}
{\rm Var}[L | S=s]
\simeq
\frac{4-\pi}{3} s 
- \frac{1}{9} \sqrt{\frac{\pi}{3}   }\sqrt{s}
- \frac{ 21 \pi + 136 }{324 } 
+ \mathcal{O}\left(\frac{1}{\sqrt{s}}\right)\ .
\label{eq:VarLSs3}
\end{equation}

\begin{figure}
\centering
\includegraphics[width=0.325\textwidth]{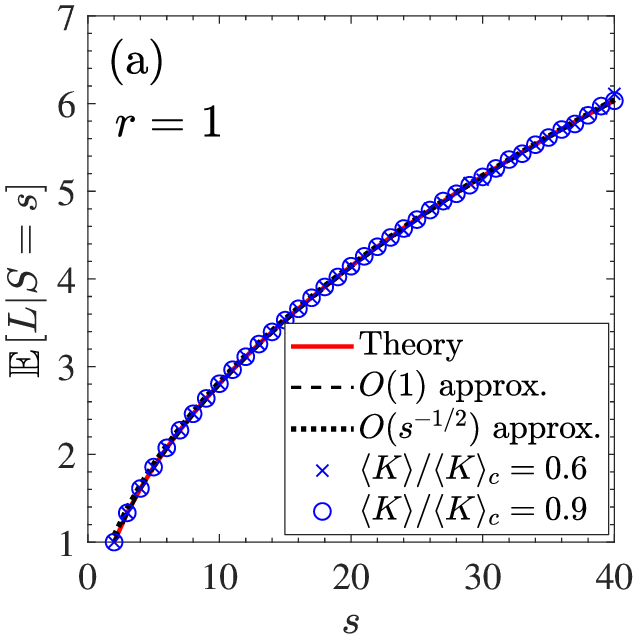}\hfill
\includegraphics[width=0.325\textwidth]{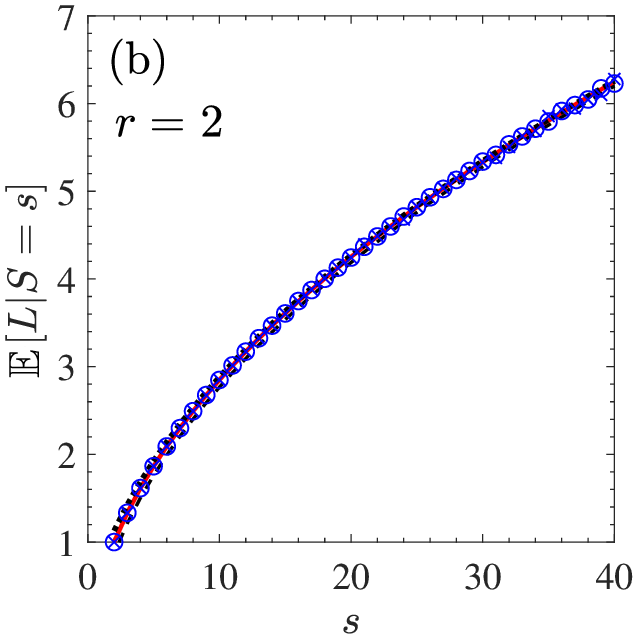}\hfill
\includegraphics[width=0.325\textwidth]{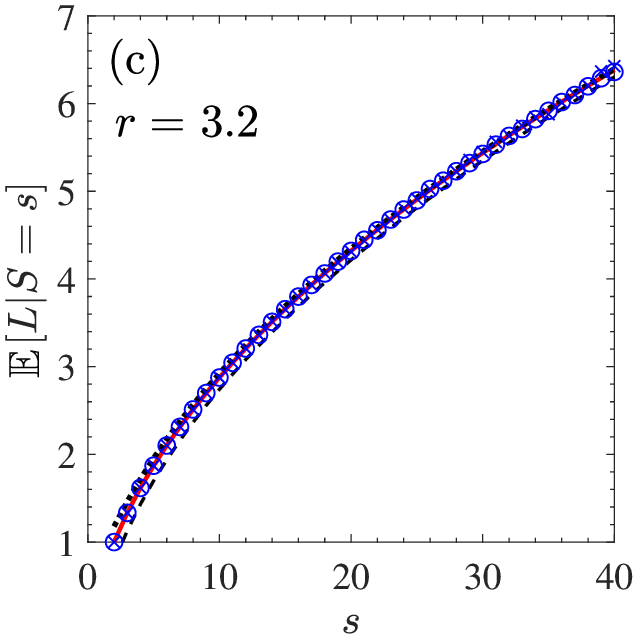}
\caption{
Analytical results (solid lines) for the variance ${\rm Var}(L|S=s)$ as a function of
the tree size $s$, in subcritical configuration model networks
with a negative-binomial degree distribution and (a) $r=1$; 
(b) $r=2$; and (c) $r=3.2$.
The analytical results,
obtained from Eq. (\ref{eq:VarLSs2}) for Fig. \ref{fig:4}(a)
and from Eq. (\ref{eq:VarSNB}) for Figs. \ref{fig:4}(b) and \ref{fig:4}(c),
are in very good agreement with the
results obtained from computer simulations (symbols) and with 
approximate results  
obtained from Eq. (\ref{eq:VarLSs3}) for Fig. \ref{fig:4}(a)
and from Eq. (\ref{eq:VarSNBasympt}) for Figs. \ref{fig:4}(b) and \ref{fig:4}(c).
}
\label{fig:4}
\end{figure}

In Fig. \ref{fig:4}(a) we present analytical results (solid line) for
the variance
${\rm Var}(L|S=s)$
of the conditional distribution $P(L=\ell | S=s)$
in subcritical configuration-model networks
with an exponential degree distribution
(namely, a negative-binomial degree distribution with $r=1$). 
The analytical results
obtained from Eq. (\ref{eq:VarLSs2})
are in very good agreement with the
results obtained from computer simulations
with $\langle K \rangle /\langle K \rangle_c =0.6$
($\times$)
and 
with $\langle K \rangle /\langle K \rangle_c =0.9$
($\circ$).
Note that the two sets of simulation results coincide,
in agreement with the conclusion that 
$P(L=\ell | S=s)$ is independent of the parameter $a$
of the network from which the trees of size $s$ were extracted.
Moreover, the approximate results, obtained from Eq. (\ref{eq:VarLSs3}),
truncated at orders ${\mathcal O}(\sqrt{s})$ 
and 
${\mathcal O}(1)$
are also in very good agreement with the simulation results.

\subsection{The negative-binomial degree distribution}

Consider a configuration-model network with a
negative-binomial distribution,
given by Eq. (\ref{eq:PKkNB1}).
Inserting $\langle K_{\rm ex} \rangle$ from Eq. (\ref{eq:KexNB}) into Eq. (\ref{eq:PL2}) 
we obtain 

\begin{equation}
P(L=\ell | L < \infty) = 
\left[ 1 - \frac{(r+1)a}{1-a} \right]
\left[ \frac{(r+1)a}{1-a} \right]^{\ell - 1}.
\label{eq:PLellNB}
\end{equation}

\noindent
Inserting $P(L=\ell | L < \infty)$ from Eq. (\ref{eq:PLellNB}) 
and $\widehat P(S=s)$ from Eq. (\ref{eq:whPSs3}) 
into Eq. (\ref{eq:sumPLell}), 
we obtain

\begin{equation}
\sum_{s=2}^\infty \binom{(r+2)s-3}{s-2}
P(L = \ell | S=s)  
(1-a)^{(r+1)s}a^{s-2} 
= 
\left[ \frac{(r+1)a}{1-a} \right]^{\ell-1}.
\label{eq:sumPLellNB}
\end{equation}

\noindent 
Changing variables from $a$ to

\begin{equation}
w = a (1-a)^{r+1}, 
\label{eq:w_def}
\end{equation}

\noindent
we rewrite Eq. (\ref{eq:sumPLellNB})
in the form

\begin{equation}
\sum_{s=2}^\infty \binom{(r+2)s-3}{s-2}P(L=\ell\mid S=s)  
w^{s-1} 
=
(r+1)^{\ell-1} a^{\ell}(w)\left[1-a(w)\right]^{-(r+\ell)},
\label{eq:sum_ws1}
\end{equation}

\noindent 
where the function $a(w)$ is a solution of Eq. (\ref{eq:w_def}).
Using the binomial expansion with a negative power,
which is given by

\begin{equation}
(1-a)^{-(r+\ell)}
=
\sum_{n=0}^{\infty} 
\binom{-r-\ell}{n}(-1)^na^n, 
\end{equation}

\noindent
we rewrite Eq. (\ref{eq:sum_ws1}) in the form

\begin{equation}
\sum_{s=2}^{\infty}
\binom{(r+2)s-3}{s-2} P(L=\ell | S=s)  
w^{s-1} =
(r+1)^{\ell-1} \sum_{n=0}^\infty 
\binom{ -r - \ell }{ n } (-1)^na^{\ell+n}(w).
\label{eq:sum_ws2}
\end{equation}

\noindent 
Using the Lagrange inversion 
theorem 
\cite{Gessel2016,Flajolet2009} 
we expand the 
right-hand side of Eq. (\ref{eq:sum_ws2})
in powers of $w$.
Equating coefficients of powers of $w$ on both sides, we
extract the conditional distribution
$P(L=\ell \mid S = s)$. 
Since Eq. (\ref{eq:w_def})
ensures that $w(0) = 0$ 
and 
$w'(0) \ne 0$, 
we can formally express 
$a^{\ell+n}(w)$ 
as a power series of the form

\begin{equation}
a^{\ell+n}(w)
=
\sum_{s=2}^{\infty} a_{s-1}^{(\ell+n)} w^{s-1}.
\label{eq:aw1}
\end{equation}

\noindent
To extract the coefficients 
$a_{s}^{(\ell)}$
we use 
Eq. \eqref{eq:Lagrange} in Appendix B,
which yields

\begin{equation} 
a_{s-1}^{(\ell+n)}  
= 
\frac{\ell+n}{s-1} \frac{1}{(s-\ell-n-1)!} 
\left\{ \frac{d^{s-\ell-n-1}}{dt^{s-\ell-n-1}} 
\left[(1-t)^{-(r+1)(s-1)} \right] \right\} \Bigg\vert_{t=0}.  
\label{eq:aw2} 
\end{equation}

\noindent
Using the binomial expansion

\begin{equation}
(1+x)^{\alpha}
=
\sum_{j=0}^\infty \binom{\alpha}{j}x^j,
\label{eq:xalpha1}
\end{equation}

\noindent
where $\alpha$ can be any real number,
we obtain

\begin{equation} 
a_{s-1}^{(\ell+n)}  
= \frac{\ell+n}{s-1} \frac{1}{(s-\ell-n-1)!} 
\left\{ \frac{d^{s-\ell-n-1}}{dt^{s-\ell-n-1}} 
\left[ \sum_{j=0}^\infty \binom{-(r+1)(s-1)}{j}t^j\right] \right\}
\Bigg\vert_{t=0}. 
\label{eq:asell1} 
\end{equation}

\noindent
Carrying out the differentiations, 
we obtain

\begin{equation} 
a_{s-1}^{(\ell+n)}  
= 
\frac{\ell+n}{s-1}  (-1)^{s-\ell - n-1} \binom{-(r+1)(s-1)}{s-\ell-n-1}.
\label{eq:asell2} 
\end{equation}

\noindent 
Inserting $a^{\ell+n}(w)$ from Eq. (\ref{eq:aw1}) into Eq. (\ref{eq:sum_ws2}) 
and using the coefficients $a_{s-1}^{(\ell+n)}$,
given by Eq. (\ref{eq:asell2}), 
we obtain

\begin{eqnarray}
&& \sum_{s=2}^\infty \binom{(r+2)s-3}{s-2}  P(L=\ell\mid S=s)  w^{s-1} 
\nonumber \\ 
&& \qquad =
(r+1)^{\ell-1} 
\sum_{s=2}^\infty 
\sum_{n=0}^{s-1-\ell} 
\binom{-r-\ell}{n} (-1)^{s-\ell-1} \frac{\ell+n}{s-1}
\binom{-(r+1)(s-1)}{s-\ell-1-n} w^{s-1}.
\label{eq:sum_sr1}
\end{eqnarray}

\noindent 
Equating coefficients of the same powers of $w$
on both sides of Eq. (\ref{eq:sum_sr1}),
we obtain

\begin{equation}
P(L=\ell\mid S=s) 
= 
\frac{1}{s-1}\frac{(r+1)^{\ell-1}}{\binom{(r+2)s-3}{s-2}}(-1)^{s-1-\ell}
\sum_{n=0}^{s-1-\ell} (\ell+n)\binom{-r-\ell}{n}\binom{-(r+1)(s-1)}{s-1-\ell-n} .
\label{eq:PLellSs7}
\end{equation}

\noindent 
Using identity (\ref{eq:SumSimplific2}) in Appendix C to evaluate the sum on the right-hand side of 
Eq. (\ref{eq:PLellSs7}), we obtain the conditional DSPL on trees of size $s$,
which is given by

\begin{equation}
P(L=\ell\mid S=s)
=
(r+1)^{\ell-1} \frac{(r+2)\ell+r}{(r+1)s+\ell-1} 
\frac{\binom{(r+2)s-3}{s-1-\ell}}{\binom{(r+2)s-3}{s-2}}\ .
\label{eq:rell1}
\end{equation}

In Figs. \ref{fig:2}(b) and \ref{fig:2}(c) we present
analytical results (solid lines) for the 
conditional distribution $P(L=\ell | S=s)$
on trees of a given size $s=10$, $20$, $30$ and $40$
(from top to bottom on the left-hand side) in subcritical
configuration-model networks with a negative-binomial degree distribution,
with $r=2$ and $r=3.2$, respectively.
The analytical results,
obtained from Eq. (\ref{eq:rell1}),
are in very good agreement with the results obtained
from computer simulations
($\circ$).

To evaluate the moments of the DSPL of configuration-model
networks with negative-binomial degree distributions 
we calculate the moment generating function
$M_{L|S}(z)$.
Inserting $P(L=\ell | S=s)$ from Eq. (\ref{eq:rell1}) into Eq. (\ref{eq:MLSz0}) 
and carrying out the summation, 
we obtain

\begin{eqnarray}
M_{L|S}(z) &=& 
\frac{e^z}{(r+1)s}\left\{(r+2)
\, _2F_1 \left( \left.
\begin{array}{c}
2, 2-s \\
(r+1)s+1
\end{array}
\right|  -(r+1) e^z
\right) 
\right.
\nonumber \\
 &+&
 \left.
r\, _2F_1 \left( \left.
\begin{array}{c}
1, 2-s \\
(r+1)s+1
\end{array}
\right|  -(r+1) e^z
\right) \right\}\ .
\label{eq:MLSzNB}
\end{eqnarray}

\noindent 
Inserting $M_{L|S}(z)$ 
from Eq. (\ref{eq:MLSzNB})
into the right-hand side of Eq. (\ref{eq:ELSs})
and carrying out the differentiation, 
we obtain

\begin{eqnarray}
\mathbb{E}[L\mid S=s] &=&
1 + \frac{(s-2)}{(r+2)s}  
\nonumber \\
&+& \frac{(r+1)(s-2)[(r+2)s-2]}{(r+2)s[(r+1)s+1]}
\, _2F_1 \left( \left.
\begin{array}{c}
1, 3-s \\
(r+1)s+2
\end{array}
\right|  -(r+1)
\right).
 \label{eq:ELSNB1}
\end{eqnarray}

\noindent 
To simplify Eq. (\ref{eq:ELSNB1}) we use two contiguous relations for the
Gauss hypergeometric function.
The first relation is the identity
(which is a variant of Eq. 15.5.16 in Ref. \cite{Olver2010})

\begin{equation}
(c+1)(1-z)
\, _2F_1 \left( \left.
\begin{array}{c}
a, b+1 \\
c+1
\end{array}
\right|  z
\right)
- (c+1)
\, _2F_1 \left( \left.
\begin{array}{c}
a-1, b+1 \\
c+1
\end{array}
\right|  z
\right)
+
(c-b) z
\, _2F_1 \left( \left.
\begin{array}{c}
a, b+1 \\
c+2
\end{array}
\right|  z
\right) = 0.
\label{eq:2F1id55}
\end{equation}

\noindent
The second contiguous relation is

\begin{equation}
\, _2F_1 \left( \left.
\begin{array}{c}
a, b \\
c
\end{array}
\right|  z
\right)
-
\, _2F_1 \left( \left.
\begin{array}{c}
a-1, b \\
c
\end{array}
\right|  z
\right)
=
\frac{b}{c}z
\, _2F_1 \left( \left.
\begin{array}{c}
a, b+1 \\
c+1
\end{array}
\right|  z
\right).
\label{eq:2F1id0}
\end{equation}

\noindent
Setting $a=1$ in Eqs. (\ref{eq:2F1id55}) and (\ref{eq:2F1id0})
and using the fact that
$\, _2F_1 \left( \left.
\begin{array}{c}
0, b  \\
c 
\end{array}
\right|  z
\right)=1$, 
we obtain the identity

\begin{eqnarray}
\, _2F_1 \left( \left.
\begin{array}{c}
1, b \\
c
\end{array}
\right|  z
\right)
=
- \frac{bz - cz +c}{c(z-1)}
+ \frac{bz^2 (c-b)}{ c(c+1)(z-1) }
\, _2F_1 \left( \left.
\begin{array}{c}
1, b+1 \\
c+2
\end{array}
\right|  z
\right).
\label{eq:2F1id}
\end{eqnarray}

\noindent
Setting $b=2-s$, $c=(r+1)s$, and $z=-(r+1)$ in Eq. (\ref{eq:2F1id}), 
and inserting the result into Eq. (\ref{eq:ELSNB1}), we obtain

\begin{equation}
\mathbb{E}[L\mid S=s] =
\, _2F_1 \left( \left.
\begin{array}{c}
1, 2-s \\
(r+1)s
\end{array}
\right|  -(r+1)
\right)\ .
\label{eq:ELSNB2}
\end{equation}

\noindent
Using Eq. (\ref{eq:2F1a}), 
we obtain

\begin{equation}
\mathbb{E}[L\mid S=s] 
= \frac{1}{r+2}\, _2F_1 \left( \left.
\begin{array}{c}
1, (r+2)s-2 \\
(r+1)s
\end{array}
\right|  \frac{r+1}{r+2}
\right)\ .
\label{eq:ELSNB3}
\end{equation}

To analyze the asymptotic behavior of  
$\mathbb{E}[L\mid S=s]$
in the large-tree limit, we use the fact that
the hypergeometric function on the right-hand side of
Eq. (\ref{eq:ELSNB3}) falls exactly at the coalescence point
of the large-parameter expansion studied in Refs.
\cite{Paris2018,Paris2020}.
Indeed, using the symmetry of the numerator parameters and identifying
$\lambda=(r+1)s$, $\epsilon=(r+2)/(r+1)$, $a=-2$, $b=1$, $c=0$, and $x=(r+1)/(r+2)$
in the notation of Refs. \cite{Paris2018,Paris2020}, one has $\epsilon x=1$.  
When one of the numerator parameters is equal to $1$,
Eq. (3.2) in Ref. \cite{Paris2018} 
is particularly convenient
(the more general uniform treatment, including the 
expansion directly at $\epsilon x=1$, is given in Sec. 4 of Ref. \cite{Paris2020}).
This yields

\begin{equation}
\mathbb{E}[L\mid S=s]
= 
\sqrt{\frac{r+1}{r+2}\frac{\pi}{2}}\sqrt{s}
-
\frac{4}{3}\frac{r}{r+2}
+
\frac{r(13r+3)-9}{12(r+2)^{3/2}}
\sqrt{  
\frac{\pi}{2(r+1)}}  
\frac{1}{\sqrt{s}}
+\mathcal{O}\left(\frac{1}{s}\right)\ .
\label{eq:ELSNBasympt}
\end{equation}

In Figs. \ref{fig:3}(b) and \ref{fig:3}(c) we present analytical results (solid line) for
the mean distance 
${\mathbb E}[L|S=s]$
between pairs of nodes
on trees of size $s$ in subcritical configuration-model networks
with a negative-binomial degree distribution,
with $r=2$ and $r=3.2$, respectively. 
The analytical results
obtained from Eq. (\ref{eq:ELSNB3})
are in very good agreement with the
results obtained from computer simulations
with $\langle K \rangle /\langle K \rangle_c =0.6$
($\times$)
and 
with $\langle K \rangle /\langle K \rangle_c =0.9$
($\circ$).
Note that the two sets of simulation results coincide,
in agreement with the conclusion that 
$P(L=\ell | S=s)$ is independent of the parameter $a$
of the network from which the trees of size $s$ were extracted.
Moreover, the approximate results, obtained from Eq. (\ref{eq:ELSNBasympt}),
truncated at orders ${\mathcal O}(1)$ 
and 
${\mathcal O}(s^{-1/2})$
are also in very good agreement with the simulation results.

Inserting the moment generating function from Eq. (\ref{eq:MLSzNB}) 
into Eq. (\ref{eq:VarLSs}), we obtain the variance 

\begin{eqnarray}
\text{Var}[L|S=s] 
&=& 
\frac{2[(r+1)s-1]}{r+2} 
- \frac{3r}{r+2}\, _2F_1 \left[ \left.
\begin{array}{c}
1, 2-s \\
(r+1)s
\end{array}
\right|  -(r+1)
\right]
\nonumber \\
&-&
\left\{ \, _2F_1 \left[ \left.
\begin{array}{c}
1, 2-s \\
(r+1)s
\end{array}
\right|  -(r+1)
\right] \right\}^2\ .
\label{eq:VarSNB}
\end{eqnarray}

\noindent 
Transforming the hypergeometric functions 
according to Eq. (\ref{eq:2F1a})
and using the coalescence
expansion of Refs. 
\cite{Paris2018,Paris2020}, 
we obtain the 
asymptotic expansion of
$\text{Var}[L\mid S=s]$,
in the large-tree limit, 
which is given by

\begin{eqnarray}
\text{Var}[L\mid S=s]
&=&
\frac{4-\pi}{2}\frac{r+1}{r+2}s 
- \sqrt{\frac{\pi}{18} \frac{r+1}{r+2}}\frac{r}{r+2}\sqrt{s}
\nonumber \\
&+&
\frac{9[\pi(3-r)-8(r+2)]+(80-39\pi)r^2}{36(r+2)^2} 
+ \mathcal{O}\left(\frac{1}{\sqrt{s}}\right)\ .
\label{eq:VarSNBasympt}
\end{eqnarray}

In Figs. \ref{fig:4}(b) and \ref{fig:4}(c) we present analytical results (solid line) for
the variance
${\rm Var}(L|S=s)$
of the distribution $P(L=\ell | S=s)$
in subcritical configuration-model networks
with negative-binomial degree distributions
with $r=2$ and $r=3.2$, respectively. 
The analytical results
obtained from Eq. (\ref{eq:VarSNB})
are in very good agreement with the
results obtained from computer simulations
with $\langle K \rangle /\langle K \rangle_c =0.6$
($\times$)
and 
with $\langle K \rangle /\langle K \rangle_c =0.9$
($\circ$).
Note that the two sets of simulation results coincide,
in agreement with the conclusion that 
$P(L=\ell | S=s)$ is independent of the parameter $a$
of the network from which the trees of size $s$ were extracted.
Moreover, the approximate results, obtained from Eq. (\ref{eq:VarSNBasympt}),
truncated at orders ${\mathcal O}(\sqrt{s})$ 
and 
${\mathcal O}(1)$
are also in very good agreement with the simulation results.

\subsection{The Poisson degree distribution}

The Poisson degree distribution 

\begin{equation}
P(K = k) = e^{-c} \frac{c^k}{k!}, \qquad k = 0,1,2, \dots
\label{eq:PoissDist1}
\end{equation}  

\noindent
is a special case of the negative-binomial degree distribution,
which is obtained 
in the limit of 
$r \to \infty$ and $a \rightarrow 0$,
under the condition that
$c=ra$ 
is held fixed and finite.
Thus, in the case of 
a subcritical network with a Poisson degree distribution
the DSPL on trees of 
size $s$ is obtained by taking the limit of
$r \to \infty$ 
in Eq. 
(\ref{eq:rell1}),
which yields

\begin{equation}
P(L=\ell\mid S=s)
=
\frac{(s-2)!}{(s-1-\ell)!} \frac{\ell+1}{s^\ell}\ .
\label{eq:PLellSsPoisson}
\end{equation}

\noindent 
Since a configuration-model network with a Poisson degree 
distribution is statistically equivalent to the 
Erd{\H o}s-R\'{e}nyi (ER) ensemble in the 
$N \to \infty$ limit, Eq. \eqref{eq:PLellSsPoisson} 
is identical to Eq. (24) in Ref. 
\cite{Budnick2023}, 
which presents the DSPL of subcritical ER networks.
The mean distance between pairs of distinct nodes in subcritical ER networks 
is given by
\cite{Budnick2023}

\begin{equation}
\mathbb{E}[L|S=s] 
= 
\frac{s\left[ e^ss^{-s}\Gamma(s+1,s)-2\right]}{s-1}  
 \end{equation}

\noindent
The large-$s$ expansion of  $\mathbb{E}[L|S=s]$
can be obtained from Eq. (\ref{eq:ELSNBasympt}), by taking the limit
of $r \rightarrow \infty$,
which yields

\begin{equation}
\mathbb{E}[L|S=s] 
= 
\sqrt{\frac{\pi}{2}}\sqrt{s}-\frac{4}{3}+\frac{13}{12}\sqrt{\frac{\pi}{2}} \frac{1}{\sqrt{s}}
+\mathcal{O}\left(\frac{1}{s}\right).
\label{eq:ELSNBasymptER}
\end{equation}

The variance of  $P(L=\ell | S=s)$ in subcritical ER networks is given by

\begin{equation}
\text{Var}[L|S=s]  = 
\frac{s\left[ 4+2s-3e^ss^{-s}\Gamma(s+1,s) \right]}{s-1} 
- \left\{ \frac{s\left[ e^ss^{-s}\Gamma(s+1,s)-2\right]}{s-1}\right\}^2.
 \end{equation}

\noindent
The large-$s$ expansion of the variance can be obtained from Eq. (\ref{eq:VarSNBasympt}), by taking the limit
of $r \rightarrow \infty$,
which yields

\begin{equation}
\text{Var}[L|S=s] 
= 
\frac{4-\pi}{2}s - \sqrt{\frac{\pi}{18} }\sqrt{s}+\frac{80-39\pi}{36} 
+ \mathcal{O}\left(\frac{1}{\sqrt{s}}\right) \ .
\label{eq:VarSNBasymptER}
\end{equation}

\noindent
Note that the expansions in Eqs. (\ref{eq:ELSNBasymptER}) and (\ref{eq:VarSNBasymptER})
include one higher order term compared to the earlier results
presented in Ref.
\cite{Budnick2023}.
The evaluation of this extra term was enabled by the special
asymptotic expansion of the hypergeometric function,
derived in Ref. 
\cite{Paris2018}.

\subsection{The binomial degree distribution}

Consider a subcritical configuration-model network with a binomial degree distribution.
Inserting $\langle K_{\rm ex} \rangle$ from Eq. (\ref{eq:KexB}) into Eq. (\ref{eq:PL2}),
we obtain

\begin{equation}
P(L=\ell\mid L<\infty)
=
[1-(m-1)p][(m-1)p]^{\ell-1}.
\label{eq:BinomialGlobalDSPL}
\end{equation}

\noindent
Inserting $\widehat P(S=s)$ from Eq. (\ref{eq:BinomialSize}) 
and $P(L=\ell | L < \infty)$ from
(\ref{eq:BinomialGlobalDSPL}) into  
Eq. (\ref{eq:sumPLell}),
we obtain

\begin{equation}
\sum_{s=2}^{\infty}
P(L=\ell\mid S=s)
\binom{(m-1)s}{s-2}
p^{s-2}(1-p)^{(m-2)s+2}
=
(m-1)^{\ell-1}p^{\ell-1}.
\label{eq:sumPLellB}
\end{equation}

\noindent
Changing variables from $p$ to 

\begin{equation}
u=p(1-p)^{m-2},
\label{eq:BinomialU}
\end{equation}

\noindent
and denoting its local inverse by $p=p(u)$, 
Eq. (\ref{eq:sumPLellB})
can be written as

\begin{equation}
\sum_{s=2}^{\infty}
P(L=\ell\mid S=s)
\binom{(m-1)s}{s-2}
u^{s-2}
=
(m-1)^{\ell-1}
p(u)^{\ell-1}
[1-p(u)]^{-2(m-1)}.
\label{eq:BinomialLagrange}
\end{equation}

\noindent
Applying the Lagrange inversion theorem to
Eq. (\ref{eq:BinomialU}), we obtain

\begin{equation}
[u^{s-2}]
\left\{
p(u)^{\ell-1}[1-p(u)]^{-2(m-1)}
\right\}
=
\frac{m+(m-2)\ell}{(m-2)s+2}
\binom{(m-1)s-\ell}{s-1-\ell}.
\label{eq:BinomialCoefficient}
\end{equation}

\noindent
Equating coefficients of $u^{s-2}$ in
Eq. (\ref{eq:BinomialLagrange}), we finally obtain

\begin{equation}
P(L=\ell\mid S=s)
=
(m-1)^{\ell-1}
[m+(m-2)\ell]
\frac{(s-2)!}{(s-1-\ell)!}
\frac{[(m-1)s-\ell]!}{[(m-1)s]!}
\label{eq:BinomialFixedSizeDSPL}
\end{equation}

\noindent
for $\ell=1,\ldots,s-1$.
As in the negative-binomial family, the parameter controlling the
mean degree $c$ of the overall network, denoted here by $p$, disappears completely
from the conditional distribution once conditioned on the component size $s$.

Several limiting cases provide useful checks on
Eq. (\ref{eq:BinomialFixedSizeDSPL}).
For $\ell=1$, it reproduces the universal result
$P(L=1\mid S=s)=2/s$ given by
Eq. (\ref{eq:UniversalNearestNeighbor}).
For $m=2$, all tree components are paths, and
Eq. (\ref{eq:BinomialFixedSizeDSPL}) 
reduces to

\begin{equation}
P(L=\ell\mid S=s)
=
\frac{2(s-\ell)}{s(s-1)}.
\label{eq:BinomialPathLimit}
\end{equation}

\noindent
At the other extreme, in the limit $m\to\infty$
(with $p=c/m$ for the underlying degree distribution),
Eq. (\ref{eq:BinomialFixedSizeDSPL}) 
coincides with the result obtained above for ER networks,
given by 
Eq. (\ref{eq:PLellSsPoisson}).

To evaluate the moments of the DSPL of configuration-model
networks with a binomial degree distribution, we proceed as in
the negative-binomial case and calculate the moment generating
function $M_{L|S}(z)$ defined in Eq. (\ref{eq:MLSz0}).
Inserting $P(L=\ell\mid S=s)$ from
Eq. (\ref{eq:BinomialFixedSizeDSPL}) into
Eq. (\ref{eq:MLSz0}) and carrying out the finite summation,
we obtain

\begin{eqnarray}
M_{L|S}(z)
&=&
\frac{e^z}{s(m-1)}
\left\{
(m-2)\,
\,{}_2F_1\left(
\left.
\begin{array}{c}
2,2-s\\
1-(m-1)s
\end{array}
\right|
(m-1)e^z
\right)
\right.
\nonumber\\
&+&
\left.
m\,
\,{}_2F_1\left(
\left.
\begin{array}{c}
1,2-s\\
1-(m-1)s
\end{array}
\right|
(m-1)e^z
\right)
\right\}.
\label{eq:MLSzBinomial}
\end{eqnarray}

\noindent
Since $2-s$ is a non-positive integer, both hypergeometric
series in Eq. (\ref{eq:MLSzBinomial}) terminate at order
$s-2$. Although the lower parameter $1-(m-1)s$ is also a
non-positive integer, the corresponding denominator
Pochhammer symbol does not vanish within the terminating
range. Thus Eq. (\ref{eq:MLSzBinomial}) is an unambiguous
finite polynomial in $e^z$.

For $m>2$ and $s\geq 3$, inserting $M_{L|S}(z)$ from
Eq. (\ref{eq:MLSzBinomial}) into Eq. (\ref{eq:ELSs})
and carrying out the differentiation, we obtain

\begin{eqnarray}
{\mathbb E}[L\mid S=s]
&=&
1-\frac{s-2}{(m-2)s}
\nonumber\\
&+&
\frac{(m-1)(s-2)[(m-2)s+2]}
{(m-2)s[(m-1)s-1]}
\,
{}_2F_1\left(
\left.
\begin{array}{c}
1,3-s\\
2-(m-1)s
\end{array}
\right|
m-1
\right).
\label{eq:ELBinomial1}
\end{eqnarray}

\noindent
This expression can be simplified using the same
hypergeometric identity derived in the negative-binomial
calculation. Setting
$b=2-s$, $c=-(m-1)s$, and $z=m-1$
in Eq. (\ref{eq:2F1id}), and inserting the resulting identity
into Eq. (\ref{eq:ELBinomial1}), we obtain

\begin{equation}
{\mathbb E}[L\mid S=s]
=
\,{}_2F_1\left(
\left.
\begin{array}{c}
1,2-s\\
-(m-1)s
\end{array}
\right|
m-1
\right).
\label{eq:ELBinomial}
\end{equation}

\noindent
Equation (\ref{eq:ELBinomial}) also holds for $s=2$, for
which it gives ${\mathbb E}[L\mid S=2]=1$.

The second moment is obtained by differentiating the moment
generating function twice and setting $z=0$,

\begin{equation}
{\mathbb E}[L^2\mid S=s]
=
\frac{\partial^2M_{L|S}(z)}{\partial z^2}
\Bigg\vert_{z=0}.
\end{equation}

\noindent
Inserting Eq. (\ref{eq:MLSzBinomial}) and simplifying the
resulting hypergeometric functions, we obtain

\begin{equation}
{\mathbb E}[L^2\mid S=s]
=
\frac{
2[(m-1)s+1]
-3m\,{\mathbb E}[L\mid S=s]
}{m-2}.
\label{eq:E2Binomial}
\end{equation}

\noindent
Using Eq. (\ref{eq:VarLSs}), or equivalently
${\rm Var}(L\mid S=s)
={\mathbb E}[L^2\mid S=s]
-\{{\mathbb E}[L\mid S=s]\}^2$,
we therefore obtain

\begin{equation}
{\rm Var}(L\mid S=s)
=
\frac{
2[(m-1)s+1]
-3m\,{\mathbb E}[L\mid S=s]
}{m-2}
-
\left\{{\mathbb E}[L\mid S=s]\right\}^2.
\label{eq:VarBinomial}
\end{equation}

\noindent
Interestingly, the binomial and negative-binomial results exhibit a useful
formal correspondence. Under the substitution 
$r\longrightarrow -m$,
the negative-binomial moment generating
function in Eq. (\ref{eq:MLSzNB}) is transformed exactly into
Eq. (\ref{eq:MLSzBinomial}). The same substitution maps the
negative-binomial expressions for the mean and variance,
Eqs. (\ref{eq:ELSNB2}) and (\ref{eq:VarSNB}), respectively,
onto Eqs. (\ref{eq:ELBinomial}) and
(\ref{eq:VarBinomial}). This correspondence is purely
algebraic and should not be interpreted as a probabilistic
continuation of the negative-binomial family to negative
values of $r$. Nevertheless, it provides a useful consistency
check and highlights the common hypergeometric structure of
the two solvable families.

The expressions for the second moment and variance,
Eqs. (\ref{eq:E2Binomial}) and (\ref{eq:VarBinomial})
are seemingly singular in their present form at $m=2$.
The mean in Eq. (\ref{eq:ELBinomial}), however, remains
regular. Indeed, plugging $m=2$ in Eq. (\ref{eq:ELBinomial}) yields

\begin{equation}
{}_2F_1\left(
\left.
\begin{array}{c}
1,2-s\\
-s
\end{array}
\right|
1
\right)
=
\frac{s+1}{3},
\end{equation}

\noindent
in agreement with the fact that every tree component is a
path when $m=2$. To obtain the remaining moments in this
case, it is simplest to use
Eq. (\ref{eq:BinomialPathLimit}) directly. This yields

\begin{equation}
{\mathbb E}[L\mid S=s]
=
\frac{s+1}{3},
\label{eq:BinomialPathMean}
\end{equation}

\noindent
and

\begin{equation}
{\rm Var}(L\mid S=s)
=
\frac{(s+1)(s-2)}{18}.
\label{eq:BinomialPathVar}
\end{equation}

\noindent
In the limit $m\rightarrow\infty$, these expressions reduce
to the corresponding Poisson/ER moments given above.
Their leading large-$s$ behavior for $m>2$ will also follow
independently from the continuum-random-tree description
in Sec. VI.

\subsection{The DSPL on tree components up to a given size}

The results obtained above can be used to calculate the DSPL
when the size of the tree component is restricted by an upper
cutoff. Consider a random pair of nodes conditioned to reside on the
same tree component and, in addition, to belong to a component of
size $S\le s$. Since $\widehat P(S=s')$ is the component-size
distribution sampled through a connected random pair, 
the corresponding
conditional size distribution is

\begin{equation}
\widehat P(S=s'\mid S\le s)
=
\frac{\widehat P(S=s')}
{\displaystyle\sum_{s''=2}^{s}\widehat P(S=s'')},
\label{eq:PhatCumulative}
\end{equation}

\noindent
where $2\le s'\le s $.
Using the law of total probability, the DSPL on tree components of
size up to $s$ becomes

\begin{equation}
P(L=\ell\mid S\le s)
=
\frac{
\displaystyle\sum_{s'=\ell+1}^{s}
P(L=\ell\mid S=s')\widehat P(S=s')
}{
\displaystyle\sum_{s'=2}^{s}\widehat P(S=s')
}.
\label{eq:PLCumulative}
\end{equation}

\noindent
The lower limit $s'=\ell+1$ in the sum in the numerator reflects the fact that
a path of length $\ell$ requires at least $\ell+1$ nodes.
For the negative-binomial degree distribution, both factors in the
numerator of Eq.~(\ref{eq:PLCumulative}) are available in closed-form
by Eqs. (\ref{eq:rell1}) and (\ref{eq:whPSs3}) 
(they are given by Eqs. (\ref{eq:BinomialSize}) and (\ref{eq:BinomialFixedSizeDSPL}) for the binomial distribution),
so the resulting distribution is given explicitly as a finite sum.

\begin{figure}
\centering
\includegraphics[width=0.325\textwidth]{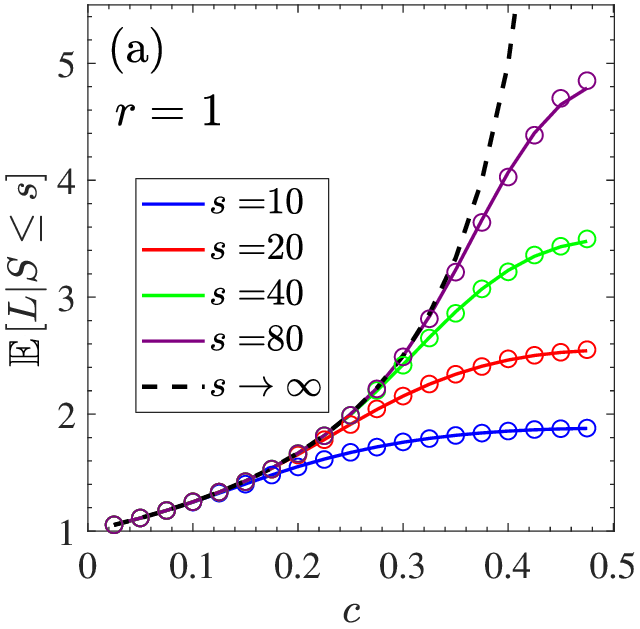}\hfill
\includegraphics[width=0.325\textwidth]{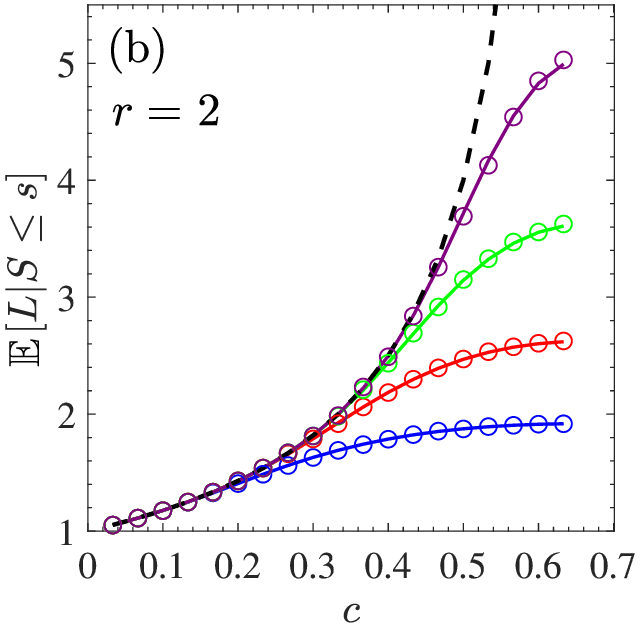}\hfill
\includegraphics[width=0.325\textwidth]{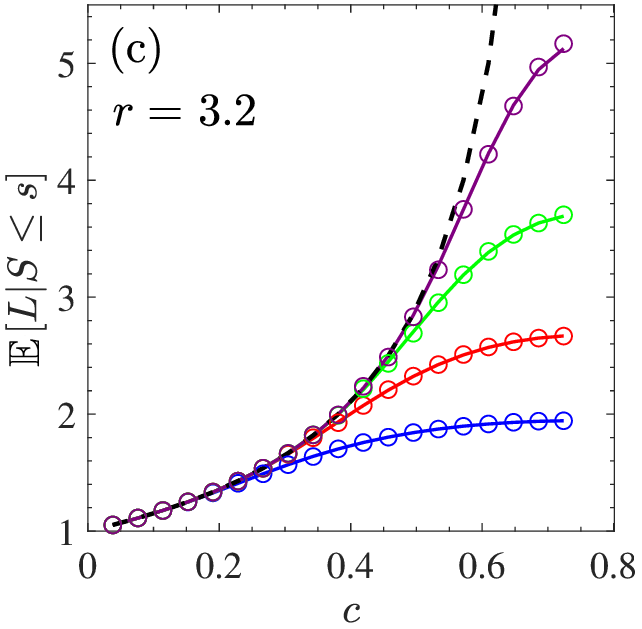}
\caption{
Analytical results (solid lines) for the 
conditional distribution $P(L=\ell | S \le s)$
on trees of size $S \le s$ in subcritical
configuration model networks with a negative-binomial distribution,
where $s=10$, $20$, $30$ and $40$ (top to bottom on the left-hand side).
The analytical results, 
obtained from Eq. (\ref{eq:PLCumulative}),  
are in very good agreement with the results
obtained from computer simulations ($\circ$).
}
\label{fig:5}
\end{figure}

In Fig. \ref{fig:5} we compare Eq. (\ref{eq:PLCumulative}) with
computer simulations for several values of the cutoff $s$.
As $s$ increases, progressively larger components are included and
the distribution approaches the DSPL obtained by sampling connected
pairs from the entire network.

The corresponding mean distance is

\begin{equation}
{\mathbb E}[L\mid S\le s]
=
\frac{
\displaystyle\sum_{s'=2}^{s}
\widehat P(S=s')\,{\mathbb E}[L\mid S=s']
}{
\displaystyle\sum_{s'=2}^{s}\widehat P(S=s')
}.
\label{eq:ELCumulative}
\end{equation}

\begin{figure}
\centering
\includegraphics[width=0.325\textwidth]{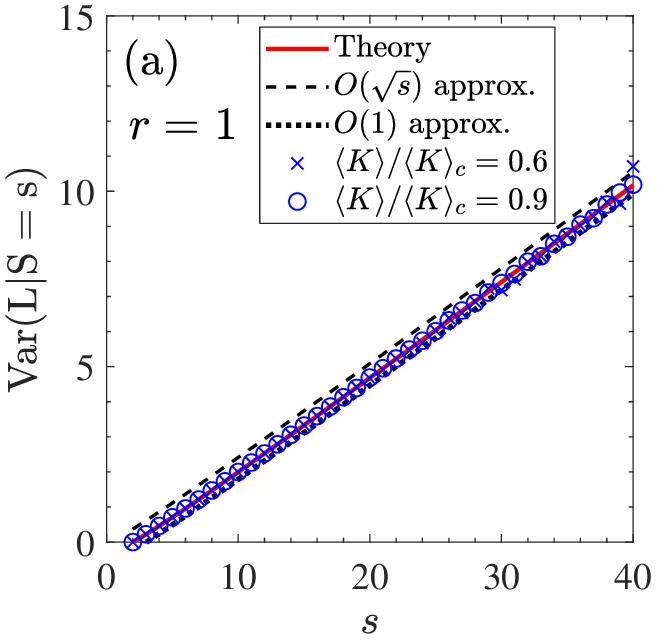}\hfill
\includegraphics[width=0.325\textwidth]{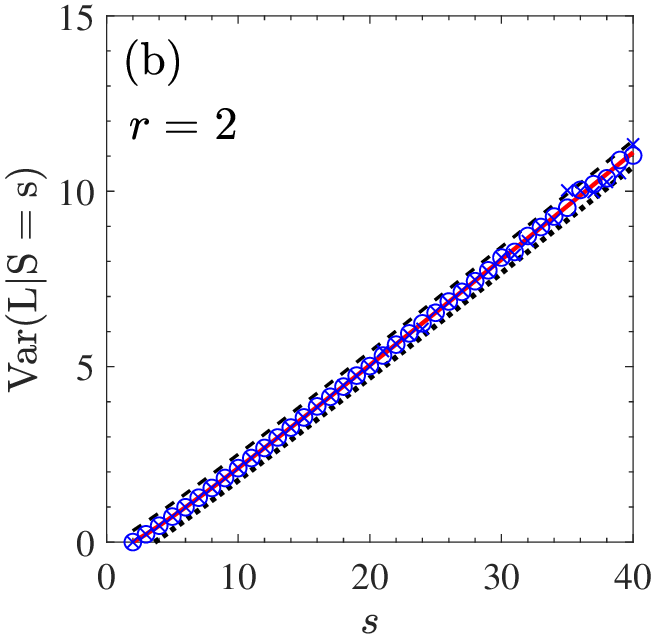}\hfill
\includegraphics[width=0.325\textwidth]{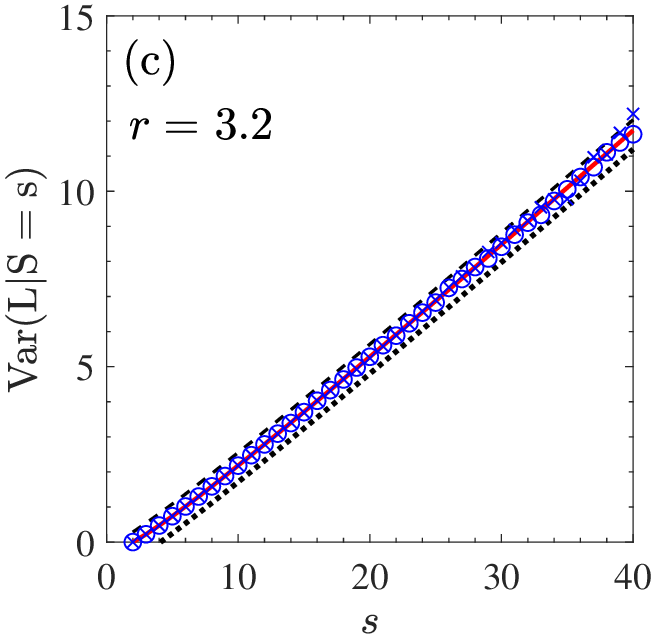}
\caption{
Analytical results (solid lines) for the mean distance 
${\mathbb E}[L|S \le s]$
between pairs of nodes
on trees of size $S \le s$,
where $s=10$, $20$, $30$ and $40$ (bottom to top on the right-hand side),
in subcritical configuration model networks
with a negative-binomial degree distribution and (a) $r=1$; 
(b) $r=2$; and (c) $r=3.2$.
The analytical results, 
obtained from Eq. (\ref{eq:ELCumulative}),
are in very good agreement with the
results obtained from computer simulations ($\circ$).
}
\label{fig:6}
\end{figure}

In Fig. \ref{fig:6} we compare the analytical results obtained from
Eq. (\ref{eq:ELCumulative}) with the results obtained from 
computer simulations.

Since $\widehat P(S=s)$ is properly normalized,
namely $\sum_{s'=2}^{\infty}\widehat P(S=s')=1$,
the limit $s\rightarrow\infty$ recovers the DSPL on all connected
pairs,

\begin{equation}
\lim_{s\rightarrow\infty}
P(L=\ell\mid S\le s)
=
P(L=\ell\mid L<\infty).
\label{eq:PLCumulativeLimit}
\end{equation}

\section{Connections to simply generated trees and the continuum random tree}

The exact results obtained above can be related to the theory of simply
generated trees and conditioned Galton--Watson trees
\cite{Janson2012,Berzunza2022}.
This connection provides an independent interpretation of the
large-$s$ behavior of the conditional DSPL derived in the previous
section.

The identification below should be understood by first taking the
large-network limit $N\rightarrow\infty$ at fixed component size $s$,
so that finite components are asymptotically trees and finite-$N$
sampling corrections disappear. The large-component limit
$s\rightarrow\infty$ is considered only after this fixed-size tree
ensemble has been identified.

Consider a labeled tree $T$ of size $s$, with degree sequence
$\{k_1,\ldots,k_s\}$.
In the configuration-model, the probability weight associated with this
particular tree, conditioned on its size, is proportional to

\begin{equation}
{\cal W}(T)
\propto
\prod_{i=1}^{s} k_i! P(K=k_i).
\label{eq:treeweight}
\end{equation}

\noindent
The factors $P(K=k_i)$ give the probability of the degree sequence,
while the $k_i!$ count the possible assignments of the stubs of vertex $i$
to the edges incident on it.
Thus, conditioned on $S=s$, the tree components form an unrooted simply
generated tree ensemble with degree weights

\begin{equation}
w_k = k! P(K=k).
\label{eq:SGweights}
\end{equation}

\noindent
The relation to the notation used in the present paper becomes
particularly transparent when one vertex of the unrooted tree is marked
as a root. According to Eqs.~(49) and (50) of
Ref.~\cite{Berzunza2022}, the corresponding weights of the non-root
vertices and of the root are, respectively,

\begin{equation}
\phi_k=\frac{w_{k+1}}{k!}
=(k+1)P(K=k+1)
=\langle K\rangle\,\widetilde P(K=k+1),
\label{eq:SGweightsNonRoot}
\end{equation}

\noindent
and

\begin{equation}
\phi_k^{(0)}=\frac{w_k}{k!}=P(K=k).
\label{eq:SGweightsRoot}
\end{equation}

\noindent
Multiplication of all the non-root weights by the same normalization
factor $1/\langle K\rangle$ does not change the distribution after
conditioning on the total size $s$, since every tree then contains
exactly $s-1$ non-root vertices.
Therefore, the marked tree can be represented as a conditioned
modified Galton--Watson tree in which the degree of the root is distributed 
according to $P(K=k)$, whereas a non-root vertex with $k$ descendants 
has total degree $k+1$ and hence weight proportional to $\widetilde P(K=k+1)$.
Equivalently, its offspring distribution is the excess-degree distribution 
generated by $G_1(z)$ in Eq. (\ref{eq:G1z0ex}).

This representation also provides another way to understand why the
conditional distribution $P(L=\ell\mid S=s)$ is independent of the
parameter $a$ for the negative-binomial family.
Using Eq.~(\ref{eq:PKkNB1}), the weight in
Eq.~(\ref{eq:treeweight}) can be written as

\begin{equation}
{\cal W}(T)
\propto
(1-a)^{rs}
a^{\sum_{i=1}^{s}k_i}
\prod_{i=1}^{s}
\frac{\Gamma(k_i+r)}{\Gamma(r)}.
\label{eq:treeweightNB}
\end{equation}

\noindent
For every tree of size $s$, the total number of edges is $s-1$.
Hence

\begin{equation}
\sum_{i=1}^{s}k_i=2(s-1).
\label{eq:treeDegreeSumCRT}
\end{equation}

\noindent
Therefore, all the dependence on $a$ in Eq.~(\ref{eq:treeweightNB}) is
contained in a common factor,
$(1-a)^{rs}a^{2(s-1)}$, which is identical for all tree topologies of
size $s$ and therefore cancels upon conditioning on $S=s$.
The parameter $a$ controls the probability of obtaining a component of
size $s$, but not the relative probabilities of its possible
topologies.

Since the fixed-size tree ensemble is independent of $a$, its geometry
may in particular be evaluated at the critical value
$a=a_c$ given by Eq.~(\ref{eq:a}).
At this critical value, the negative-binomial excess-degree
distribution given in Eq.~(\ref{eq:ExcessNB}) has mean unity,
$\langle K_{\rm ex}\rangle=1$, as follows also from
Eq.~(\ref{eq:KexNB}), while its variance is

\begin{equation}
{\rm Var}(K_{\rm ex})
=
\frac{r+2}{r+1}.
\label{eq:ExcessVarCRT}
\end{equation}

\noindent
The corresponding non-root offspring distribution is therefore
critical with finite, nonzero variance. Thus, although the original
network is subcritical, its fixed-size tree ensemble has exactly
the same relative topology weights as the critical representative
of the corresponding family, and its large-$s$ limit may be
analyzed using the critical conditioned modified Galton--Watson
description \cite{Kennedy1975,Janson2012,Berzunza2022}.

We can now connect this observation directly to the distance profile
studied in Ref.~\cite{Berzunza2022}.
Let $\Lambda_s(\ell)$ denote the number of ordered pairs of vertices at
distance $\ell$ in a random tree of size $s$.
Berzunza Ojeda and Janson show that, for a critical conditioned
Galton--Watson tree with finite, nonzero offspring variance
$0<\sigma^2<\infty$, the rescaled distance profile converges
in distribution
as $s \to \infty$  
according to

\begin{equation}
s^{-3/2}
\Lambda_s\left(x\sqrt{s}\right)
\longrightarrow
\frac{\sigma}{2}
\Lambda_{\rm CRT}\left(\frac{\sigma x}{2}\right),
\label{eq:CRTprofile}
\end{equation}

\noindent
where $\Lambda_s$ is extended to noninteger arguments by linear
interpolation.
The function $\Lambda_{\rm CRT}(x)$,
on the right-hand side of Eq. (\ref{eq:CRTprofile}),
is a random continuous function describing
the density of distances between random points in the Brownian
continuum random tree. 
The corresponding result also holds for the
unrooted simply generated trees relevant here
\cite{Berzunza2022}.

The relation between this distance profile and the DSPL used in the
present paper is simple. Since $\Lambda_s(\ell)$ counts ordered pairs
at distance $\ell$
for $\ell\geq 1$, dividing by the total number of pairs gives

\begin{equation}
P(L=\ell\mid S=s)
=
\frac{{\mathbb E}[\Lambda_s(\ell)]}{s(s-1)}.
\label{eq:CRTtoDSPL}
\end{equation}

\noindent
The expectation of the limiting CRT distance profile is known explicitly.
In the normalization of Ref.~\cite{Berzunza2022},

\begin{equation}
{\mathbb E}\left[\Lambda_{\rm CRT}(x)\right]
=
4x e^{-2x^2}.
\label{eq:CRTmeanProfile}
\end{equation}

\noindent
Taking the expectation of Eq.~(\ref{eq:CRTprofile}),
which is justified by the moment bounds of
Ref.~\cite{Berzunza2022}, and using
Eqs.~(\ref{eq:CRTtoDSPL}) and
(\ref{eq:CRTmeanProfile}), we obtain

\begin{equation}
\lim_{s\to\infty}
\sqrt{s}\,
P\left(
L=\left\lfloor x\sqrt{s}\right\rfloor
\mid S=s
\right)
=
\sigma^2 x
\exp\left(-\frac{\sigma^2x^2}{2}\right).
\label{eq:CRTgeneralRayleigh}
\end{equation}

\noindent
where $\lfloor x\rfloor$ denotes the integer part of $x$.
For the present negative-binomial family,
Eq.~(\ref{eq:ExcessVarCRT}) gives
$\sigma^2=(r+2)/(r+1)$. Inserting the critical offspring variance into
Eq.~(\ref{eq:CRTgeneralRayleigh}), we obtain

\begin{equation}
\lim_{s\to\infty}
\sqrt{s}\,
P\left(
L=\left\lfloor x\sqrt{s}\right\rfloor
\mid S=s
\right)
=
\frac{r+2}{r+1}\,
x\,
\exp\left[
-\frac{r+2}{2(r+1)}x^2
\right].
\label{eq:NBCRTDSPL}
\end{equation}

\noindent
The right-hand side of Eq.~(\ref{eq:NBCRTDSPL}) is a Rayleigh
probability density. Thus the CRT theory predicts not only the
$\sqrt{s}$ scale of the distances, but also the scaling form
of the DSPL in the limit of large trees.

As a direct check, the mean and variance of the Rayleigh distribution
in Eq.~(\ref{eq:NBCRTDSPL}) give

\begin{equation}
{\mathbb E}[L\mid S=s]
\sim
\sqrt{\frac{r+1}{r+2}\frac{\pi}{2}}\sqrt{s},
\label{eq:CRTmeanCheck}
\end{equation}

\noindent
and

\begin{equation}
{\rm Var}(L\mid S=s)
\sim
\frac{4-\pi}{2}
\frac{r+1}{r+2}s.
\label{eq:CRTvarianceCheck}
\end{equation}

\noindent
These are precisely the leading terms of the asymptotic expansions
obtained independently from the exact calculation in
Eqs. (\ref{eq:ELSNBasympt}) and (\ref{eq:VarSNBasympt}).

The same fixed-size cancellation occurs for the binomial family.
Indeed, using Eq. (\ref{eq:BinomialDegree}) in
Eq. (\ref{eq:treeweight}), all the dependence on $p$ is contained in
the factor

\begin{equation}
p^{\sum_i k_i}(1-p)^{ms-\sum_i k_i}
=
p^{2(s-1)}(1-p)^{(m-2)s+2},
\end{equation}

\noindent
which is common to all tree topologies of size $s$,
due to Eq. (\ref{eq:treeDegreeSumCRT}). 
The fixed-size
tree geometry is therefore independent of $p$.

For $m>2$ at the critical point $p=p_c=1/(m-1)$, 
given by Eq. (\ref{eq:PcB}), the
excess-degree distribution,
obtained from Eq. (\ref{eq:G1zB}),
becomes

\begin{equation}
K_{\rm ex}
\sim
{\rm Binomial}\left(m-1,\frac{1}{m-1}\right),
\end{equation}

\noindent
with mean unity and variance

\begin{equation}
\sigma^2
=
{\rm Var}(K_{\rm ex})
=
\frac{m-2}{m-1}.
\label{eq:BinomialCRTvariance}
\end{equation}

\noindent
Substituting this result into Eq. (\ref{eq:CRTgeneralRayleigh}) gives,
in particular,

\begin{equation}
{\mathbb E}[L\mid S=s]
\simeq
\sqrt{\frac{m-1}{m-2}\frac{\pi}{2}}\sqrt{s},
\label{eq:BinomialCRTMean}
\end{equation}

\noindent
and

\begin{equation}
{\rm Var}(L\mid S=s)
\simeq
\frac{4-\pi}{2}\frac{m-1}{m-2}s.
\label{eq:BinomialCRTVar}
\end{equation}

\noindent
These expressions are consistent with the large-$s$ behavior of the
exact mean and variance obtained for the binomial family in Sec.~V,
and thus provide an independent asymptotic check of those results.

The case of $m=2$ is exceptional. 
Here $p_c=1$ lies at the boundary of
the parameter range and the corresponding critical offspring
distribution is degenerate, with $K_{\rm ex}=1$ almost surely and
zero variance. The CRT scaling therefore does not apply. We return
to this boundary case below, where its different distance scaling
emerges naturally from the large-deviation analysis.

The continuum-random-tree result describes the typical metric window,
$\ell={\mathcal O}(\sqrt{s})$. The exact finite-$s$ distributions of Sec.~V
contain additional information: besides providing finite-size
corrections within this window, they also allow us to probe distances
far beyond it. We now consider the regime in which the distance is
extensive in the component size.
Consider the scaling
$\ell = \lfloor \alpha s \rfloor$,
with $0 < \alpha < 1$ held fixed as $s\rightarrow\infty$. 
A distance of this magnitude requires the path connecting the two
selected vertices itself to contain a finite fraction of all vertices
in the component. Such events therefore 
preferentially probe unusually elongated, path-like realizations
of the tree ensemble. For the nondegenerate
branching families considered here they are exponentially rare and
lie on the large-deviation scale, far from the typical
${\mathcal O}(\sqrt{s})$ scale.

We first consider the negative-binomial family. Applying Stirling's
formula directly to the exact result in Eq.~(\ref{eq:rell1}), with
$\ell=\lfloor\alpha s\rfloor$, gives the logarithmic asymptotic form

\begin{equation}
P(L=\lfloor\alpha s\rfloor\mid S=s)
=
\exp\left[-s I_r(\alpha)+o(s)\right],
\label{eq:NBLargeDeviation}
\end{equation}

\noindent
The rational factor in Eq. (\ref{eq:rell1}) contributes only
subexponentially in $s$ while
the exponential contribution arises from
the factor of $(r+1)^\ell$ together with the factorial ratio.
Also, $I_r(\alpha)$ is a large-deviation rate function,
defined by

\begin{equation}
I_r(\alpha)
=
(1-\alpha)\ln(1-\alpha)
+
(r+1+\alpha)
\ln\left(
\frac{r+1+\alpha}{r+1}
\right).
\label{eq:NBRateFunction}
\end{equation}

\noindent
The rate function satisfies $I_r(0)=I_r'(0)=0$ and
$I_r(\alpha)>0$ for $0<\alpha<1$.
Expanding Eq. (\ref{eq:NBRateFunction}) for small $\alpha$, we obtain

\begin{equation}
I_r(\alpha)
=
\frac{1}{2}
\frac{r+2}{r+1}\alpha^2
+
O(\alpha^3)
=
\frac{\sigma^2}{2}\alpha^2
+
O(\alpha^3),
\label{eq:NBRateSmallAlpha}
\end{equation}

\noindent
where $\sigma^2=(r+2)/(r+1)$ is precisely the variance of the
critical offspring distribution obtained in
Eq.~(\ref{eq:ExcessVarCRT}).

A closely analogous result follows from the exact result for the binomial
distribution in Eq.~(\ref{eq:BinomialFixedSizeDSPL}). 
For $m>2$,

\begin{equation}
P(L=\lfloor\alpha s\rfloor\mid S=s)
=
\exp\left[-s I_m(\alpha)+o(s)\right],
\label{eq:BinomialLargeDeviation}
\end{equation}

\noindent
where $I_m(\alpha)$ is a large-deviation rate function,
which is defined by

\begin{equation}
I_m(\alpha)
=
(1-\alpha)\ln(1-\alpha)
+
(m-1-\alpha)
\ln\left(
\frac{m-1}{m-1-\alpha}
\right).
\label{eq:BinomialRateFunction}
\end{equation}

\noindent
When $m>2$, the function $I_m(\alpha)$ obeys
$I_m(0)=I_m'(0)=0$ and $I_m(\alpha)>0$ for
$0<\alpha<1$.
Again the quadratic behavior near the origin is determined by the
critical offspring variance,

\begin{equation}
I_m(\alpha)
=
\frac{1}{2}
\frac{m-2}{m-1}\alpha^2
+
O(\alpha^3)
=
\frac{\sigma^2}{2}\alpha^2
+
O(\alpha^3),
\label{eq:BinomialRateSmallAlpha}
\end{equation}

\noindent
where now $\sigma^2=(m-2)/(m-1)$, as found in
Eq.~(\ref{eq:BinomialCRTvariance}). 
Notice also that the two rate
functions share a Poisson/ER limit. 
Taking either
$r\rightarrow\infty$ in Eq.~(\ref{eq:NBRateFunction}) or
$m\rightarrow\infty$ in Eq.~(\ref{eq:BinomialRateFunction}) gives

\begin{equation}
I_{\rm ER}(\alpha)
=
\alpha+(1-\alpha)\ln(1-\alpha).
\label{eq:ERRateFunction}
\end{equation}

A more refined expansion of the exact finite-$s$ expressions,
including their leading prefactors, is given in
Appendix D. 
It is found that in the scaling regime where
$\ell \rightarrow \infty$ 
and 
$\ell=o(s^{2/3})$,
the conditional DSPL is given by

\begin{equation}
P(L=\ell \mid S=s)
\sim
\sigma^2\frac{\ell}{s}
\exp\left(
-\frac{\sigma^2\ell^2}{2s}
\right),
\label{eq:ModerateDistance}
\end{equation}

\noindent
with the appropriate value of $\sigma^2$ for each family. 
For $s^{1/2} \ll \ell \ll s^{2/3}$ this expression describes the
moderate-deviation tail between the CRT and linear-distance regimes.
Setting $\ell=\lfloor x \sqrt{s}\rfloor$ with fixed $x > 0$ in Eq. (\ref{eq:ModerateDistance}) ,
we recover the central CRT scaling law, given by Eq.~(\ref{eq:CRTgeneralRayleigh}). 
The Brownian-CRT regime may therefore be viewed as the
small-$\alpha$ matching limit of the large-deviation description,
with $\alpha=\ell/s=x/\sqrt{s}\rightarrow0$. Conversely, the full rate
functions given by Eqs.~(\ref{eq:NBRateFunction}) and
(\ref{eq:BinomialRateFunction}) contain information about the far tail
$\ell=O(s)$ that is not captured by the CRT limit.

The case of $m=2$ provides an instructive and qualitatively different
boundary case, as shown in Eq.~(\ref{eq:BinomialPathLimit}).
For $\ell=\lfloor\alpha s\rfloor$ this gives

\begin{equation}
\lim_{s \rightarrow \infty} 
s\, P(L=\lfloor\alpha s\rfloor\mid S=s)
=
2(1-\alpha).
\label{eq:PathLinearScaling}
\end{equation}

\noindent
Thus, defining the random variable
$X=L/s$, 
where $0 < x < 1$,
we obtain the scaling limit

\begin{equation}
P(x) = 2(1-x),
\label{eq:PathScalingDistribution}
\end{equation}

\noindent
which is often referred to as a triangular distribution.
As a consistency check, this limiting density gives
${\mathbb E}[X]=1/3$ and ${\rm Var}(X)=1/18$, in agreement with the
leading large-$s$ behavior of the exact results
${\mathbb E}[L\mid S=s]=(s+1)/3$ and
${\rm Var}(L\mid S=s)=(s+1)(s-2)/18$ derived in Sec.~V.

Thus $L/s$ has a nondegenerate limiting distribution, rather than
$L/\sqrt{s}$. In particular, linear distances are typical rather than
exponentially rare, and

\begin{equation}
-\lim_{s\rightarrow\infty}
\frac{1}{s}
\ln
P(L=\lfloor\alpha s\rfloor\mid S=s)
=
0.
\label{eq:PathZeroRate}
\end{equation}

\noindent
Equivalently, the large-deviation rate function collapses to
$I_2(\alpha)=0$ throughout $0<\alpha<1$. This is also obtained
formally by setting $m=2$ in
Eq.~(\ref{eq:BinomialRateFunction}). The disappearance of the
exponential cost is consistent with the vanishing offspring variance
at $m=2$ and explains, from the large-deviation perspective, why the
CRT scaling becomes singular in this case. The distinction is sharp:
for $m>2$ typical distances scale as $\sqrt{s}$ and distances of order
$s$ are exponentially suppressed, whereas for $m=2$ the component is
a path and distances of order $s$ occur with finite probability
density on the scale $L/s$.

Taken together, these results reveal two complementary asymptotic
regimes of the same exact fixed-size DSPL. The
continuum-random-tree limit describes typical distances
$\ell=O(\sqrt{s})$, whereas, for the nondegenerate branching cases, the rate functions
describe the exponentially rare extensive distances $\ell=O(s)$.
The quadratic expansion of the large-deviation rate function
reproduces the exponential factor of the Rayleigh scaling law.
The refined overlap asymptotics recover its prefactor as well.
Thus the CRT and large-deviation descriptions are two limits of the
same finite-$s$ distribution rather than unrelated asymptotic
results.

The case $m=2$ marks a different metric scaling class. The critical
offspring variance vanishes, the $\sqrt{s}$ CRT scale ceases to
apply, and $L/s$ instead approaches the nondegenerate distribution
in Eq.~(\ref{eq:PathScalingDistribution}). Consequently, distances
of order $s$ are typical rather than exponentially rare.

\section{Discussion}

The results obtained above reveal several distinct levels of
finite-component geometry in subcritical configuration-model
networks. It is useful first to distinguish the three distance
distributions considered in this work. The distribution
$P(L=\ell\mid S=s)$ describes the internal geometry of a component
whose size is fixed. The distribution $P(L=\ell\mid S\leq s)$
averages over a restricted range of component sizes and provides a
bridge between fixed-size and network-level statistics. Finally,
$P(L=\ell\mid L<\infty)$ describes the distance between two vertices
conditioned only on their belonging to the same connected component.
These distributions answer different questions and, correspondingly,
exhibit different forms of universality.

At the global level, the conditional DSPL
$P(L=\ell\mid L<\infty)$ is a geometric distribution, which depends on the degree
distribution only through the mean excess-degree
$\langle K_{\rm ex}\rangle$. 
This result reflects the branching
structure encountered while exploring a locally tree-like
configuration-model component. Details of the degree distribution
that are important for the shape of an individual finite component
are averaged out at this level. The same branching parameter controls
both the connectivity probability and the divergence of the distance
moments as the percolation threshold is approached. Thus, when
$\epsilon=1-\langle K_{\rm ex}\rangle\rightarrow0^+$, the mean
connected-pair distance diverges as $\epsilon^{-1}$ and its variance
as $\epsilon^{-2}$. These powers coincide with those of the
subcritical ER model, illustrating a simple form of global
universality.

The collapse shown in Fig. \ref{fig:1} makes this global universality directly visible across degree
distributions with very different supports, including the 
ternary and power-law examples. This result is broader than the NEF structure
for the fixed-size problem. The global law follows from the branching structure
and is controlled only by $\langle K_{\rm ex} \rangle$, whereas the parameter-independence of 
$P(L=\ell | S=s)$
within the NEF families follows from the stronger cancellation of the exponential degree
tilt after conditioning on the component size.

A different picture emerges when the component size is fixed.
For the negative-binomial and binomial families studied here, 
the parameter controlling the distance from the percolation threshold
affects the abundance of components of size $s$, but does not affect
their relative internal topology weights once that size is imposed.
In the negative-binomial family this is the
parameter $a$, and in the binomial family it is $p$. The cancellation
follows directly from the tree identity
$\sum_i k_i=2(s-1)$: the exponential degree tilt contributes the same
factor to every tree topology of a given size and therefore disappears
upon conditioning on $S=s$. This separation between component
abundance and conditional component geometry is one of the central
structural features of the present results.

For the nondegenerate cases, the same observation explains why the
fixed-size ensemble may be evaluated using the critical representative
of the corresponding family. Although the original network is
subcritical, the distribution over tree topologies conditioned on
$S=s$ has the same relative weights as at the critical representative.
In the large-$s$ limit this gives a direct connection to conditioned
Galton--Watson trees and the Brownian continuum random tree.
For any nondegenerate finite-variance critical offspring law,
typical distances are of order $\sqrt{s}$ and, after rescaling, their
distribution approaches the Rayleigh form derived in Sec.~VI. The
offspring variance $\sigma^2$ retains information about the family
through the metric scale, while the functional form of the limiting
distribution is universal.

The emergence of the Rayleigh distribution upon conditioning on the component size 
can also be understood in terms of the statistical cost associated with increasing
the distance between the two selected nodes. While the geometric distribution 
characterizing the unrestricted ensemble reflects a constant branching factor, 
conditioning on the tree size imposes a global constraint on the number of nodes 
available to accommodate the path and its surrounding branches. 
As manifested by the product representations in Appendix D, 
the statistical penalty associated with extending the path increases 
approximately linearly with its length. The accumulated logarithmic penalty is thus 
quadratic in $\ell$, giving rise to the factor $\exp[-\sigma^2\ell^2/(2s)]$.
Together with the linear prefactor, this yields the Rayleigh form of the DSPL.

The negative-binomial and binomial examples provide two complementary
realizations of this structure. The former has unbounded degree
support, whereas the latter has bounded degree support. Nevertheless,
both exhibit the same cancellation of the subcritical control
parameter, the same critical-tree interpretation, and the same
Brownian-CRT scaling mechanism. 
This common Poisson limit provides a useful check
on the exact finite-size expressions and shows that the ER case sits
naturally within both solvable branches rather than constituting an
isolated example.

The exact finite-$s$ distributions also reveal a hierarchy of metric
scales that is invisible in the CRT limit alone. The Brownian-CRT
regime describes typical distances $L=O(\sqrt{s})$, while the exact
laws also determine the extensive tail $L=\alpha s$. For the
nondegenerate branching ensembles these events are exponentially rare,
with the rate functions derived in Sec.~VI. Their small-$\alpha$
behavior matches continuously onto the CRT Rayleigh law, showing that
the central scaling regime and the extensive large-deviation tail are
two limits of the same finite-size distribution. Geometrically, the
far tail probes components containing anomalously long macroscopic
geodesics.

The case $m=2$ makes the distinction particularly sharp. At this
boundary the critical offspring law becomes degenerate and every
finite tree component is a path. Consequently the Brownian-CRT
scaling ceases to apply: distances are of order $s$ rather than
$\sqrt{s}$, and $L/s$ approaches the nondegenerate triangular
distribution derived above. Equivalently, the large-deviation rate
function collapses to zero. 
The path case should
therefore not be viewed merely as a singular parameter value of the
CRT formulas; it belongs to a different metric scaling class.

The distribution $P(L=\ell \mid S \leq s)$ 
on tree components of size up to $s$
provides an
additional link between the fixed-size and global descriptions. For
small cutoffs it emphasizes the geometry of small tree components,
whereas increasing the cutoff progressively incorporates the full
component-size mixture. In the limit of $s \rightarrow \infty$ it
converges to $P(L = \ell \mid L < \infty)$. This interpolation makes
explicit how the simple global geometric law emerges from a mixture
of much richer fixed-size distance distributions.
It also demonstrates how slowly the distribution converges.
This can be attributed to the strong effect of large trees, 
in spite of their rarity.

Although many commonly studied empirical networks contain a giant
connected component,
the subcritical regime should not be interpreted only as the absence
of a giant component in an entire observed system. Finite-component
statistics arise naturally in several broader settings. Even a
supercritical configuration-model network contains a finite-component
sector outside the giant component, which can be described by an
associated subcritical branching process \cite{Newman2007}. Finite
components are also the relevant objects in transmission networks
below an epidemic threshold, and in networks driven below threshold
by immunization, edge or vertex removal, failure, or other forms of
intervention. In these settings, component size describes how large
a surviving cluster or finite outbreak is, whereas the conditional
DSPL describes how that cluster is organized internally. Components
of the same size may be compact and highly branched, or elongated and
nearly path-like, with correspondingly different internal distances.

The configuration model is also useful as a degree-distribution-based
null model for finite-component geometry. Temporal contact networks,
thresholded similarity networks, spatial systems, and empirical
fragmentation processes may contain clustering, geometry, memory,
or other correlations that are absent from the configuration model.
In such cases the present results need not be interpreted as an exact
microscopic description. Instead, they provide the finite-component
distance statistics expected from random stub pairing subject to the
degree distribution. Deviations from these predictions can then be
used to identify additional structural organization beyond degree
heterogeneity alone.

An especially direct physical interpretation follows from electrical
networks. Let $L_{ij}$ denote the graph distance between vertices
$i$ and $j$, and let $R_{ij}$ denote their effective resistance when
each edge has unit resistance. On a tree there is a unique path
between the two vertices, and all resistors on that path are connected
in series. Hence

\begin{equation}
R_{ij}=L_{ij}.
\end{equation}

\noindent
The complete conditional DSPL obtained here is therefore also the
complete conditional distribution of effective resistance. The
Brownian-CRT regime implies typical resistances of order $\sqrt{s}$,
whereas the linear-distance large-deviation rate functions equally
describe anomalously large resistances of order $s$. In the path
case $m=2$, resistances of order $s$ instead become typical. The same
identity implies the equality of the Kirchhoff and Wiener indices for
each tree component, since both are obtained by summing the
corresponding pairwise quantities over all unordered vertex pairs.

There is also a direct random-walk consequence. If $H_{ij}$ denotes
the mean first-passage time from $i$ to $j$, the commute time
$C_{ij}=H_{ij}+H_{ji}$,
which is a symmetrized version of the mean first-passage time, 
satisfies the standard resistance identity 
\cite{Chandra1989}

\begin{equation}
C_{ij}=2|E|R_{ij}=2(s-1)L_{ij},
\end{equation}

\noindent
because a tree of size $s$ contains $s-1$ edges. Thus the entire
fixed-size DSPL determines the corresponding commute-time
distribution by a simple rescaling. Typical commute times are of
order $s^{3/2}$ in the nondegenerate CRT regime, whereas they are of
order $s^2$ in the path case. 
The $s^{3/2}$ scale is consistent with the process-level result of
Croydon, who showed that simple random walks on conditioned
Galton-Watson and related random discrete trees converge to Brownian
motion on the continuum random tree when space is scaled by
$s^{-1/2}$ and time is accelerated by $s^{3/2}$
\cite{Croydon2008}.
The metric distinction identified here therefore
has a corresponding dynamical interpretation.

Several limitations of the present analysis should also be kept in
mind. The results concern the large-$N$ subcritical regime, in which
finite components are asymptotically dominated by trees. At finite
$N$, and increasingly close to the critical window, unicyclic and
more complicated finite components produce corrections to the pure
tree picture. The configuration model also neglects clustering,
degree correlations, spatial constraints, and growth history. In
addition, the Brownian-CRT asymptotics require a critical offspring
law with finite, nonzero variance. Heavy-tailed offspring laws may
lead instead to stable-tree limits or other scaling regimes, while
the degenerate $m=2$ case studied here illustrates that even within
the present families the metric universality class can change when
this condition fails.

These observations suggest several natural extensions. A first step
beyond the tree approximation would be to include finite components
with a small number of surplus edges. In that case shortest-path and
resistance distances no longer coincide, and the difference
$L_{ij}-R_{ij}$ quantifies the reduction of electrical distance produced by redundant
parallel paths. Weighted edges provide another
extension, in which the geometrical fluctuations of the path are
combined with fluctuations of the individual edge resistances.
Beyond shortest paths, the same fixed-size tree ensembles could also
be used to study all-walk observables such as communicability, which
retain information about branching and excursions away from the
geodesic even for pairs having the same shortest-path distance
\cite{Estrada2011}. 
Other directions include additional solvable
degree families, heavy-tailed component ensembles, and the systematic
study of how clustering, correlations, or spatial structure modify
the fixed-size distance laws obtained here.

Overall, the results demonstrate that conditioning on component size
reveals a level of organization that is largely hidden in global
subcritical-network observables. Globally, connected-pair distances
are governed by a single branching parameter. At fixed size, a much
richer part of the internal distance geometry becomes visible,
leading to exact discrete laws, critical-tree and CRT interpretations,
finite-size corrections, and large-deviation information extending
all the way to the path boundary. The separation between component
abundance and internal geometry, together with the common structure
found in the negative-binomial, binomial, and Poisson limits, suggests
that finite-component conditioning provides a useful framework for
understanding both the geometry and the dynamics of fragmented random
networks.

\section{Summary}

We presented analytical results for the  DSPL  
in subcritical configuration-model networks.
In the large-network limit,
such networks consist of finite tree components,
whose sizes $s$ are non-extensive in the overall network size $N$.
We showed that the DSPL 
between pairs of nodes that reside on the same tree component 
follows a geometric distribution of the form
$P(L=\ell | L < \infty) = (1 - \langle K_{\rm ex} \rangle) \langle K_{\rm ex} \rangle^{\ell-1}$,
where $\langle K_{\rm ex} \rangle < 1$ 
is the mean excess-degree of the network.
This implies that the DSPL does not depend on other features of the degree 
distribution $P(K=k)$.

Focusing on degree distributions that
belong to the natural exponential family of discrete distributions,
we used the Lagrange inversion method to 
obtain a closed-form expression for
the DSPL on trees of size $s$,
denoted by
$P(L=\ell | S=s)$.
The inversion was enabled by the fact that for such degree distributions
the distribution
$P(L=\ell | S=s)$ 
does not depend on the mean degree $c$ of the network
from which the tree components of size $s$ were extracted. 

We applied this approach to configuration-model
networks with negative-binomial, exponential, Poisson and binomial 
degree distributions 
and calculated
the mean and the variance of the distances
between pairs of nodes that reside on a 
tree component of size $s$.
It is found that
${\mathbb E}[L|S=s]$ scales as $\sqrt{s}$,
which implies that subcritical tree components
are not small-world networks.
In fact, in the large-$s$ limit the distribution
of $L/\sqrt{s}$
converges toward a Rayleigh distribution,
whose parameter $\sigma$ is given by 
$\sigma^2 = {\rm Var}(K_{\rm ex})$,
where ${\rm Var}(K_{\rm ex})$ is the variance of the distribution of excess degrees.
This universal behavior in the large-$s$ limit is
in agreement with the density of distances between
random points in the Brownian continuum random tree.

The exact finite-$s$ distributions also enable us to analyze the probabilities
of distances that are much larger than the typical distance. 
In particular, for distances of order $s$ we obtained explicit large-deviation rate 
functions for the negative-binomial and the binomial families.
The quadratic behavior of these rate functions near the origin,
together with the corresponding prefactors obtained from 
the exact distributions, reproduces the Rayleigh scaling law.
An exceptional case is provided by the binomial degree distribution
with $m=2$, for which every tree component is a path.
In this case the typical distance scales linearly with $s$,
and the distribution of $L/s$ converges to a triangular distribution.

\appendix

\section{Sufficient statistic}

In this Appendix 
(a) we provide a formal definition of the concept 
of sufficient statistic; 
(b) explain how this concept can 
be used to determine whether the degree distribution 
on trees of a given size, 
$P(K=k\mid S=s)$,
is independent of the parameter $a$; 
(c) introduce the natural exponential family of 
distributions and their role in our analysis, and 
(d) explain the relation to the conditional DSPL, 
$P(L=\ell\mid S=s)$.

\subsection{Formal definition}

Consider a sample of $s$ independent and identically 
distributed random variables, 
$\mathbf{k}=(k_1, \dots, k_s)$, 
drawn from a probability mass function  
$P_a(K = k)$, 
where the subscript indicates the 
parametric dependence on $a$. 
A function $T(\mathbf{k})$ 
is called a 
\textit{sufficient statistic} 
for the parameter $a$ 
if the joint probability conditioned 
on 
$T(\mathbf{k}) = t_s$, 
which is denoted by 
$P(\mathbf{K}=\mathbf{k} \mid T = t_s)$, 
is independent of $a$ 
\cite{Fisher1922}. 

To place our discussion on solid grounds, 
we present a criterion that determines under 
what conditions on 
$P_a(K=k)$, $T(\mathbf{k})$ 
is a sufficient statistic. 
The Fisher–Neyman 
factorization theorem
\cite{Fisher1922,Neyman1935} 
states that $T(\mathbf{k})$ 
is a sufficient statistic for $a$ 
if (and only if) the joint probability mass function of 
$\mathbf{K}$ can be factorized as follows

\begin{equation}
P_a(\mathbf{K}=\mathbf{k}) = h(\mathbf{k})g_a\left(T(\mathbf{k})\right),
\label{eq:FisherNeyman}
\end{equation}

\noindent 
where $h(\bf k)$ and $g_a(x)$ are two non-negative 
functions, and $h$ is independent of $a$. 
Below we show that if $P_a({\bf K=k})$
factorizes as in Eq. (\ref{eq:FisherNeyman}), then the  
probability $P(\mathbf{K}=\mathbf{k} \mid T = t_s)$, 
is independent of $a$. 
This follows immediately from the definition of the 
conditional joint probability mass function of $s$ 
independent and identically distributed random variables. 
For convenience, we use the Kronecker delta to enforce the 
condition $T(\mathbf{k}) = t_s$.

\begin{equation}
P(\mathbf{K}=\mathbf{k}\mid T=t_s) 
 = \frac{P_a(\mathbf{K}=\mathbf{k}) 
\delta\left(  T(\mathbf{k}),t_s \right)}{\sum_{\mathbf{k}'}
P_a(\mathbf{K}=\mathbf{k'})\delta\left(  T(\mathbf{k'}),t_s \right)}
\label{eq:PKT1}
\end{equation}

Inserting the factorization of $P_a(\mathbf{K}=\mathbf{k})$,
given by Eq. (\ref{eq:FisherNeyman}) into the right-hand side of Eq. (\ref{eq:PKT1}),
we obtain

\begin{equation}
P(\mathbf{K}=\mathbf{k}\mid T=t_s) 
= \frac{h(\mathbf{k})g_a(T(\mathbf{k}))\delta\left(  T(\mathbf{k}),t_s \right)}{\sum_{\mathbf{k}'}h(\mathbf{k'})g_a(T(\mathbf{k'}))\delta\left(  T(\mathbf{k'}),t_s \right)}
\label{eq:PKT2}
\end{equation}

\noindent
Using the Kronecker delta, we replace $T(\bf k)$ by $t_s$ 
in the function $g_a(x)$ and obtain

\begin{equation}
P(\mathbf{K}=\mathbf{k}\mid T=t_s) 
= \frac{h(\mathbf{k})g_a(t_s)\delta\left(  T(\mathbf{k}),t_s \right)}{\sum_{\mathbf{k}'}  
h(\mathbf{k'})g_a(t_s)\delta\left(  T(\mathbf{k'}),t_s \right)}
\label{eq:PKT3}
\end{equation}

\noindent
Canceling the common factor $g_a(t_s)$ in the numerator and the
denominator, we obtain

\begin{equation}
P(\mathbf{K}=\mathbf{k}\mid T=t_s) 
= \frac{h(\mathbf{k})\delta
\left(  T(\mathbf{k}),t_s \right)}{\sum_{\mathbf{k}'}h(\mathbf{k'})
\delta\left(  T(\mathbf{k'}),t_s \right)},
\label{eq:PKT4}
\end{equation}

\noindent 
which is clearly independent of the parameter $a$.
The proof provides a simple 
explanation for the theorem: 
the dependence of the joint probability mass function on $a$
enters through a factor that depends only on $T(\mathbf{k})$.
This factor cancels upon conditioning on $T(\mathbf{k}) = t_s$.
Note that since $P(\mathbf{K}=\mathbf{k}\mid T=t_s)$
is independent of $a$, every marginal distribution obtained
from this conditional joint probability mass function
is also independent of $a$.
For instance, the probability that a randomly 
selected member of the sample carries the value $k$,

\begin{align}
P\left(K=k\mid T=t_s \right) 
&= \sum_{k_2,\dots,k_s} 
P\left(K = k, K_2 = k_2,\dots,K_s=k_s\mid T=t_s \right) 
\label{eq:Marg}
\end{align}

\noindent
is independent of $a$ too. 

\subsection{Relating the concept to our work}

In an ensemble of subcritical configuration-model 
networks, each network instance consists of 
isolated tree components
\cite{Bollobas2001}.
This implies that for any connected 
component of size $s$ 

\begin{equation}
\sum_{i=1}^s k_i = 2(s-1), 
\label{eq:TreeCondition}
\end{equation}

\noindent 
where $\{k_i\}_{i=1}^s$ are the degrees of the 
nodes within that tree component, drawn from the underlying 
degree distribution $P_a(K=k)$. As a result, to determine 
for which choices of $P_a(K=k)$ the conditional distribution 
$P(K=k\mid S=s)$ is independent of $a$, we must identify 
those for which the corresponding sufficient statistic is 

\begin{equation}
T(\mathbf{k})=\sum_{i=1}^s k_i 
\label{eq:Tk}
\end{equation}

\noindent
for \textit{every} 
sample size $s$. If we are given a generic degree 
distribution, $P_a(K=k)$, the factorization theorem 
provides a criterion: if we can find two functions, 
$h$ and $g_a$, such that the joint degree distribution satisfies

\begin{equation} 
P_a(\mathbf{K}=\mathbf{k}) = \prod_{i=1}^s 
P_a(K_i=k_i) = h\left(\mathbf{k}\right) g_a 
\left( \sum_{i=1}^s k_i \right),
\end{equation}

\noindent 
then indeed the sum $ \sum_{i=1}^s k_i$ 
is a sufficient statistic.
This implies that the conditional 
joint degree distribution, 
$P\left(\mathbf{K}=\mathbf{k} \mid \sum_{i=1}^s k_i = 2(s-1) \right)$, 
is independent of $a$. From Eq. (\ref{eq:Marg}), 
we conclude that the marginal distribution 
$P\left( K=k \mid S=s\right)$ 
is also independent of $a$.

\subsection{The natural exponential family of distributions}

In the following, we would like to argue that the 
broadest family of distributions for which 
$ T(\mathbf{k}) = \sum_{i=1}^s k_i $ is a sufficient 
statistic for every $s$ is the so-called 
{\it natural exponential family} (NEF) 
of distributions 
\cite{Morris1983}. 
This family consists of the probability mass functions
that can be expressed in the form

\begin{equation}
P_a(K=k) = f_{\vec{\theta}}(k) \exp\left[\eta_{\vec{\theta}}
(a) k - A_{\vec{\theta}}(a)\right]\ .
\label{eq:NatExp}
\end{equation}

\noindent 
where 
$ f_{\vec{\theta}}(k) $ 
is a nonnegative 
function independent of $ a $, and 
$ \eta_{\vec{\theta}}(a) $ 
and 
$ A_{\vec{\theta}}(a) $ 
are functions of 
$ a $. 
The vector 
$\vec{\theta}$ 
encodes additional parameters, 
which we consider fixed and therefore, for ease of notation, 
disregard. To make the case, note that given 
(\ref{eq:NatExp}), indeed 
$ T(\mathbf{k})$, 
given by 
Eq. (\ref{eq:Tk}),
is a sufficient statistic for every $ s $, since

\begin{equation}
P_a(\mathbf{K}=\mathbf{k}) = \left[ \prod_{i=1}^s f(k_i) \right] 
\exp \left[ \eta(a) \sum_{i=1}^s k_i - s A(a) \right],
\label{eq:NatExp2}
\end{equation}

\noindent 
which is exactly the desired factorization. 
Next, we use the {\it Pitman–Koopman–Darmois} (PKD) 
theorem 
\cite{Darmois1935,Pitman1936,Koopman1936} 
to argue 
that no other distribution does the job. 
First, note that the NEF is a subset of the broader 
exponential family of distributions 
\cite{Andersen1970}, 
which includes all 
probability mass functions that can be expressed as

\begin{equation}
P_a(K=k) = f(k) \exp\left[\eta(a) M(k) - A(a)\right],
\label{eq:ExpFamily}
\end{equation}

\noindent 
with $M(k)$ some arbitrary function. 
The PKD theorem asserts that  only 
probability mass functions in 
the exponential family possess a sufficient statistic 
whose dimension does not grow unboundedly with 
the sample size $s$. 
This means that for a probability mass function that {\it does not} 
belong to the exponential family, a sufficient statistic 
for a parameter $ a $ in a sample of size $ s = 10 $ 
might be two-dimensional, meaning that two restrictions 
are needed for the conditional distribution to be 
independent of $a$. 
For $s =20 $, the number of restrictions
might increase to 10, and so on. 
In our case, the 
information we possess is one-dimensional, 
meaning there is only one constraint on the nodes' 
degrees, regardless of the size of the sampled tree 
they belong to. Therefore, by the PKD theorem, only 
probability mass functions in the exponential family are relevant candidates 
from which we can expect a single scalar condition such 
as $ T(\mathbf{k})$,
given by Eq. (\ref{eq:Tk}),
to be a sufficient 
statistic for every value of $s$. This dimensionality argument 
makes the exponential family the broadest pool of 
candidates for $P_a(K=k)$. 
However, it is easy to convince 
oneself that there is no other choice for $M(k)$ other than 
$M(k)=k$ that enables a factorization of the form 
(\ref{eq:NatExp2}). This narrows down the list to the NEF, 
which completes the argument. 

The most important canonical examples of the NEF with discrete support
are the binomial distribution with fixed $m$ and the negative-binomial
distribution with fixed $r$. The geometric distribution is obtained
from the negative-binomial family by setting $r=1$. The Poisson
distribution arises as a limiting case of either family. For the
binomial distribution, the Poisson limit is obtained by taking
$m\rightarrow\infty$ and $p\rightarrow0$ such that
$m p \rightarrow c$. For the negative-binomial distribution, it is obtained
by taking $r\rightarrow\infty$ and $a\rightarrow0$ while keeping
$r a \rightarrow c$. Thus the Poisson distribution may be viewed as the
common limiting case of the two canonical discrete NEF families.

\subsection{Relation to the DSPL on trees of a given size}

In the previous subsection, we argued that the NEF is the 
broadest family of distributions for which the conditional 
degree distribution, $P(K=k\mid S=s)$, in a configuration-model network 
is independent of $a$. But what does this 
imply for the conditional DSPL, $P(L=\ell\mid S=s)$? 
The claim is that $P(L=\ell\mid S=s)$ is independent of $a$ as well.

To see why, we express it as a weighted sum over the DSPL 
conditioned on the tree topology, $\tau_s$

\begin{equation}
P(L=\ell\mid S=s) = \sum_{\tau_s} P(L=\ell \mid\tau_s)P(\tau_s). 
\label{eq:TopologiesSum} 
\end{equation}

\noindent 
Here, $P(\tau_s)$ represents the probability 
of generating a topology $\tau_s$ in a subcritical 
configuration model, given that the tree size is $s$. 
For each topology, $P(L=\ell\mid\tau_s)$ consists 
of fixed values. For instance, in a star of size $s=5$, we have 

\begin{eqnarray}
P(L=1\mid 5\text{-star}) &= \frac{4}{\binom{5}{2}}  
\nonumber \\
\ P(L=2\mid 5\text{-star}) &= \frac{6}{\binom{5}{2}}, 
\end{eqnarray}

\noindent 
and $0$ otherwise. That is, conditioning on the exact 
topology completely determines the DSPL, rendering 
it independent of the underlying distribution from 
which the topology was drawn. Furthermore, since 
the configuration model is entirely random except for 
the nodes' degrees, $P(\tau_s)$ is fully determined by the
 joint degree distribution on connected components of 
 size $s$, 
 $P(\mathbf{K}=\mathbf{k}\mid S=s)$. 
 In the previous section, we showed that if the 
 underlying degree distribution of the entire 
 graph belongs to the NEF, then 
 $P(\mathbf{K}=\mathbf{k}\mid S=s)$ 
 is independent of $a$. This makes the 
 right-hand side of (\ref{eq:TopologiesSum}) independent of 
 $a$, and consequently, the left-hand side must be as well. 
 Moreover, note that this argument extends beyond 
 the DSPL - it should hold for any structural property 
 that is entirely determined by the topology.

\section{Lagrange inversion theorem}

Below, we present the Lagrange inversion theorem,
which is an important tool in the derivation of the
conditional distribution
$P(L=\ell | S=s)$. 
Given a function $y = f(x)$, which is analytic near the origin, 
and whose derivative satisfies 
$f'(0) \neq 0$, the function $f(x)$ is locally invertible around $x = 0$. 
We further assume that $f(0) = 0$ and denote its inverse function by $x(y)$. 
Then, for a positive integer $k$, the Lagrange 
inversion theorem 
\cite{Gessel2016,Flajolet2009} 
guarantees that $x^k(y)$ admits a power series expansion 
around $y = 0$
of the form

\begin{equation}
x^k(y) = \sum_{n=1}^\infty c_n^{(k)} y^n ,
\end{equation}  

\noindent 
where the coefficients are given by  

\begin{equation}
c_n^{(k)} = \frac{k}{n} [t^{n-k}] \left\{ \left( \frac{t}{f(t)} \right)^n \right\},
\end{equation}

\noindent
where $[t^n]$ is the series coefficient operator.
In other words, $[t^n] \left\{ g(t) \right\}$
is the coefficient of the $t^n$ power in the 
Taylor series of $g(t)$ around $t=0$.
In practice, for $n \ge k$, this coefficient is given by

\begin{equation}
c_n^{(k)} = 
\frac{k}{n} \frac{1}{(n-k)!} 
\left\{ \frac{d^{n-k}}{dt^{n-k}} 
\left[\left(\frac{t}{f(t)}\right)^n  \right] \right\} \Bigg\vert_{t=0}.
\label{eq:Lagrange}
\end{equation}  

\noindent
Note that $c_n^{(k)} = 0$ when $n < k$.

\section{A useful identity}

A significant simplification can be made by observing that

\begin{align}
(-1)^{s-1-\ell}\sum_{n=0}^{s-1-\ell} &(\ell+n)
\binom{-r-\ell}{n}\binom{-(r+1)(s-1)}{s-1-\ell-n} \nonumber \\
&=\ell(-1)^{s-1-\ell}\sum_{n=0}^{s-1-\ell} 
\binom{-r-\ell}{n}\binom{-(r+1)(s-1)}{s-1-\ell-n} \nonumber \\ &
+ (\ell+r)(-1)^{s-2-\ell} \sum_{n=0}^{s-2-\ell} \binom{-r-\ell-1}{n}
\binom{-(r+1)(s-1)}{s-2-\ell-n}\ .
\label{eq:SumSimplific0}
\end{align}

\noindent 
Next, we use the Chu-Vandermonde identity 
(Eq. 15.4.24 in Ref. \cite{Olver2010}), which states that 
for every 
$\alpha,\beta\in\mathbb{C}$ 
and 
$p\in\mathbb{N}$, 
the following equality holds

\begin{equation}
\sum_{n=0}^p \binom{\alpha}{n}\binom{\beta}{p-n} 
= \binom{\alpha+\beta}{p} .
\label{eq:ChuVan}
\end{equation}

\noindent 
Hence, Eq. (\ref{eq:SumSimplific0}) can be expressed as

\begin{eqnarray}
& &   (-1)^{s-1-\ell}     \sum_{n=0}^{s-1-\ell}    
(\ell+n)\binom{-r-\ell}{n}\binom{-(r+1)(s-1)}{s-1-\ell-n} \nonumber \\
&=&  \ell(-1)^{s-1-\ell} \binom{-r-\ell-(r+1)(s-1)}{s-1-\ell} 
\nonumber \\
&+ & (\ell+r)(-1)^{s-2-\ell} \binom{-r-\ell-1-(r+1)(s-1)}{s-2-\ell} .
\label{eq:SumSimplific1}
\end{eqnarray}

\noindent 
Then, using the property of the binomial coefficient,

\begin{equation}
\binom{n}{k}=(-1)^k \binom{k-n-1}{k} ,
\end{equation}

\noindent 
it follows that Eq. (\ref{eq:SumSimplific1}) can be written as

\begin{align}
(-1)^{s-1-\ell}\sum_{n=0}^{s-1-\ell} &(\ell+n)
\binom{-r-\ell}{n}\binom{-(r+1)(s-1)}{s-1-\ell-n} \nonumber \\
&=\ell\binom{(r+2)s-3}{s-1-\ell}+(\ell+r)\binom{(r+2)s-3}{s-2-\ell} \nonumber \\
&=\binom{(r+2)s-3}{s-1-\ell} \left[ \frac{(r+2)\ell+r}{(r+1)s+\ell-1} \right](s-1).
\label{eq:SumSimplific2}
\end{align}

\section{Moderate-distance expansion of the fixed-size DSPL}

In this appendix we derive the asymptotic form used in
Eq. (\ref{eq:ModerateDistance}). 
We consider the scaling limit where
$s \rightarrow \infty$ and $\ell \rightarrow \infty$
such that $\ell=o(s^{2/3})$.
In particular, $\ell/s\rightarrow0$. We treat the negative-binomial
and binomial families separately.

\subsection{Negative-binomial family}

Starting from the exact fixed-size distribution in
Eq.~(\ref{eq:rell1}), and using Gamma-function identities for the
ratio of binomial coefficients, the probability can be written
exactly as

\begin{equation}
P(L=\ell\mid S=s)
=
\frac{(r+2)\ell+r}{(r+1)s+\ell-1}
\prod_{j=1}^{\ell-1}
\frac{
1-\frac{j+1}{s}
}{
1+\frac{j-1}{(r+1)s}
}.
\label{eq:NBModerateProduct}
\end{equation}

\noindent
Taking the logarithm of the product and using
$\ln(1+x)=x+O(x^2)$ and $\ln(1-x)=-x+O(x^2)$ gives

\begin{align}
\ln
\prod_{j=1}^{\ell-1}
\frac{
1-\frac{j+1}{s}
}{
1+\frac{j-1}{(r+1)s}
}
&=
-\frac{1}{s}
\sum_{j=1}^{\ell-1}(j+1)
-\frac{1}{(r+1)s}
\sum_{j=1}^{\ell-1}(j-1)
+O\left(\frac{\ell^3}{s^2}\right)
\nonumber\\
&=
-\frac{1}{2}
\frac{r+2}{r+1}
\frac{\ell^2}{s}
+
O\left(
\frac{\ell}{s}
+
\frac{\ell^3}{s^2}
\right).
\label{eq:NBModerateExponent}
\end{align}

\noindent
Introducing

\begin{equation}
\sigma_r^2=\frac{r+2}{r+1},
\end{equation}

\noindent
which is the critical offspring variance obtained in
Eq.~(\ref{eq:ExcessVarCRT}), the rational prefactor in
Eq.~(\ref{eq:NBModerateProduct}) satisfies

\begin{equation}
\frac{(r+2)\ell+r}{(r+1)s+\ell-1}
=
\sigma_r^2\frac{\ell}{s}
\left[
1+
O\left(
\frac{1}{\ell}
+
\frac{\ell}{s}
\right)
\right].
\label{eq:NBModeratePrefactor}
\end{equation}

\noindent
Combining Eqs.~(\ref{eq:NBModerateExponent}) and
(\ref{eq:NBModeratePrefactor}), and noting that
$\ell=o(s^{2/3})$ implies
$\ell^3/s^2=o(1)$, we obtain

\begin{equation}
P(L=\ell\mid S=s)
\sim
\sigma_r^2\frac{\ell}{s}
\exp\left(
-\frac{\sigma_r^2\ell^2}{2s}
\right).
\label{eq:NBModerateFinal}
\end{equation}

\subsection{Binomial family}

For the binomial family with $m>2$, the exact result
Eq.~(\ref{eq:BinomialFixedSizeDSPL}) can similarly be written as

\begin{equation}
P(L=\ell\mid S=s)
=
\frac{m+(m-2)\ell}{(m-1)s}
\prod_{j=1}^{\ell-1}
\frac{
1-\frac{j+1}{s}
}{
1-\frac{j}{(m-1)s}
}.
\label{eq:BinomialModerateProduct}
\end{equation}

\noindent
Taking the logarithm of the product gives

\begin{align}
\ln
\prod_{j=1}^{\ell-1}
\frac{
1-\frac{j+1}{s}
}{
1-\frac{j}{(m-1)s}
}
&=
-\frac{1}{s}
\sum_{j=1}^{\ell-1}(j+1)
+
\frac{1}{(m-1)s}
\sum_{j=1}^{\ell-1}j
+
O\left(\frac{\ell^3}{s^2}\right)
\nonumber\\
&=
-\frac{1}{2}
\frac{m-2}{m-1}
\frac{\ell^2}{s}
+
O\left(
\frac{\ell}{s}
+
\frac{\ell^3}{s^2}
\right).
\label{eq:BinomialModerateExponent}
\end{align}

\noindent
Defining

\begin{equation}
\sigma_m^2=\frac{m-2}{m-1},
\end{equation}

\noindent
in agreement with Eq. (\ref{eq:BinomialCRTvariance}), the prefactor
satisfies

\begin{equation}
\frac{m+(m-2)\ell}{(m-1)s}
=
\sigma_m^2\frac{\ell}{s}
\left[
1+O\left(\frac{1}{\ell}\right)
\right].
\label{eq:BinomialModeratePrefactor}
\end{equation}

\noindent
Therefore,

\begin{equation}
P(L=\ell\mid S=s)
\sim
\sigma_m^2\frac{\ell}{s}
\exp\left(
-\frac{\sigma_m^2\ell^2}{2s}
\right),
\label{eq:BinomialModerateFinal}
\end{equation}

\noindent
again for $\ell\rightarrow\infty$ with
$\ell=o(s^{2/3})$.

Thus both solvable families have the common form

\begin{equation}
P(L=\ell\mid S=s)
\sim
\sigma^2\frac{\ell}{s}
\exp\left(
-\frac{\sigma^2\ell^2}{2s}
\right),
\end{equation}

\noindent
where $\sigma^2$ is the variance of the corresponding critical
offspring distribution. This is Eq.~(\ref{eq:ModerateDistance}) of
the main text.

\end{document}